\documentclass[twoside,11pt]{article}

\usepackage{jmlr2e}

\usepackage{comment}
\renewenvironment{proof}[1][Proof]{\par\noindent{\bf #1\ }}{\hfill\BlackBox\\[2mm]}
\newcommand{\PE}{\textup{\textsc{PossibleEffects}}}
\usepackage{amsmath}
\usepackage{mathrsfs}
\usepackage{algorithm}
\usepackage{algorithmic}
\usepackage{booktabs}
\usepackage{tikz}
\usetikzlibrary{arrows.meta,backgrounds}
\usepackage[shortlabels]{enumitem}
\usepackage{lastpage}
\usepackage[capitalise,noabbrev]{cleveref}   
\usepackage{tikz}
\usetikzlibrary{arrows.meta}
\tikzset{inl/.style={baseline=-0.55ex, inner sep=1pt, font=\small,
  >={Stealth[length=1.3mm]}, line width=0.4pt}}

\newcommand{\igraph}[1]{\tikz[inl,x=0.55cm,y=0.45cm]{#1}}

\newtheorem{assumption}{Assumption}

\newtheorem{defn}{Definition}
\crefname{assumption}{Assumption}{Assumptions}
\Crefname{assumption}{Assumption}{Assumptions}
\crefname{defn}{Definition}{Definitions}
\crefname{example}{Example}{Examples}
\crefname{algorithm}{Algorithm}{Algorithms}
\crefname{table}{Table}{Tables}
\crefname{proposition}{Proposition}{Propositions}
\crefname{lemma}{Lemma}{Lemmas}
\crefname{remark}{Remark}{Remarks}
\crefname{corollary}{Corollary}{Corollaries}

\newcommand{\GI}{\mathcal{G}_{\mathcal{I}}}
\newcommand{\pa}{\mathrm{pa}}
\newcommand{\sib}{\mathrm{sib}}
\newcommand{\adj}{\mathrm{adj}}
\newcommand{\An}{\mathrm{An}}
\newcommand{\clean}{\mathrm{clean}}
\newcommand{\doop}{\textnormal{do}}
\newcommand{\ci}{\mathrel{\perp\!\!\!\perp}}
\newcommand{\nci}{\mathrel{\not\perp\!\!\!\perp}}
\newcommand{\rev}{\leftrightarrow}
\newcommand{\GW}[1]{\mathcal{G}_W(#1)}

\tikzset{
  v/.style={inner sep=1.5pt,fill=white},
  dir/.style={-{Latex[length=2mm]}},
  lat/.style={-{Latex[length=2mm]}, densely dashed},
  red/.style={color=red},
  cbox/.style={draw, densely dashed, rounded corners=3pt, gray,
               minimum width=6mm, minimum height=6mm},
  hl/.style={line width=6pt,black!15,line cap=round,line join=round},
  lab/.style={font=\scriptsize,inner sep=1pt},   
  del/.style={gray!70,densely dotted},
}
\newcommand{\panel}[1]{\par\smallskip{\small #1}}

\jmlrheading{1}{2026}{1-\pageref{LastPage}}{--/--}{--/--}{00-0000}{Teh}

\ShortHeadings{ Transportability under Markov Equivalence}{Teh}
\firstpageno{1}

\begin{document}

\title{Transporting Causal Effects across Domains under Markov Equivalence}

\author{\name Kai Z. Teh \email kaizhiteh@hotmail.com \\
       \addr Department of Statistical Science\\
       University College London\\
       London, United Kingdom}

\editor{TBD}

\maketitle

\begin{abstract}
Applications often need a treatment's effect in a population with no data
of its own, such as a new hospital or country, so the effect must be
borrowed from related populations. We study when a conditional causal
effect in such a target domain can be computed from several source domains,
when the domains differ in the mechanisms of known variables and the shared
causal graph is known only up to a maximally oriented partially directed acyclic graph (MPDAG), as learned from data and
background knowledge. We first show which edge orientations the sources
reveal through comparisons between pairs of them, and give an algorithm
that recovers the resulting MPDAG with fewer comparisons. For any MPDAG, we
then give necessary and sufficient conditions for the effect to be
transportable, which can be tested without enumerating
all the graphs represented by the MPDAG. When the effect is not transportable, a
procedure returns exactly the set of target effects consistent with the
sources.
\end{abstract}


\section{Introduction}
\label{sec:intro}

Causal effects are often needed in a population in which they cannot be
estimated directly: a treatment studied in one country is to be adopted in
another, or a policy evaluated in several regions is to be applied in a
region with no data. \emph{Transportability} asks when such an effect in a
target domain can be computed from data on other, source, domains. In the framework of \citet{bareinboim2012} and \citet{lee2020}, the domains
share a causal graph and differ in the mechanisms of known nodes: for
example, two cities may share how a drug acts on recovery but differ in the
age distribution of their patients, so that only the mechanism of age
differs. Graphical criteria on the shared graph then decide
whether the target effect is determined by the sources.

These criteria take the causal graph as given. In many applications the
graph is unknown and is learned from data, for example gene regulatory
effects from expression data \citep{maathuis2010}, protein signalling
networks from single-cell measurements \citep{sachs2005}. Observational data identify such a graph
only up to a Markov equivalence class \citep{verma1990,andersson1997}. Interventional data
\citep{hauser2012,yang2018}, differences between domains \citep{mooij2020}
and background knowledge \citep{meek1995} narrow the class, which is
represented by an MPDAG, and causal effects can still be identified from an
MPDAG \citep{perkovic2020,laplante2025}.

We combine the two problems. The target domain has no data; the source
domains provide observational and interventional data; all domains share an
unknown causal DAG; and we know at which variables the mechanisms of each
pair of domains differ. We ask when the conditional target effect
$\pi^0(y\mid\doop(x),z)$ is determined by the source distributions. Our
contributions are as follows.
\begin{itemize}
  \item \emph{Orientability} (\cref{sec:orient}). We show which edge
    orientations of the causal graph the source domains reveal through comparisons
    between pairs of them, and give an algorithm that recovers them with
    fewer comparisons.
  \item \emph{Transportability} (\cref{sec:transport,sec:poly}). We give
    necessary and sufficient conditions for transportability when the causal
    graph is known only up to the equivalence class learned from the
    sources. The conditions involve all graphs in the class, but can be
    checked on polynomially many explicit graphs.
  \item \emph{Beyond transportability} (\cref{sec:ida}). When the effect is
    not transportable but takes finitely many possible values, a procedure
    returns exactly the set of target effects consistent with the sources.
\end{itemize}
\Cref{sec:prelim} gives background and the setting, \cref{sec:discussion}
concludes, and proofs are in the appendices.

\paragraph{Related work.}
Our setting combines two features: (a) the causal graph is known only up
to an equivalence class; and (b) there are several source domains whose
mechanisms differ from the target's at known nodes.

\emph{Transportability with a known graph} has (b). Graphical criteria decide transportability from one source, usually
a source experiment combined with observational target data
\citep{pearl2011,bareinboim2012}, from several sources
\citep{bareinboim2013meta,bareinboim2013mz}, and from arbitrary combinations
of observational and experimental data \citep{lee2020}; when an effect is not
transportable, \citet{jalaldoust2024} bound it. All take the selection
diagram, the causal graph with the discrepancies, as given, so they lack (a).

\emph{Identification under Markov equivalence} has (a) but a single domain.
Effects are identified from a CPDAG or MPDAG \citep{perkovic2020,laplante2025}
or a PAG \citep{jaber2018}, by search over all graphs consistent with the data
\citep{hyttinen2015}, or from several candidate classes \citep{teh2025};
otherwise IDA \citep{maathuis2009} lists the possible values and
\citet{bellot2024} bounds them.

\emph{Multi-domain causal discovery} has (a) and (b) but stops at the
structure: it learns equivalence classes of selection diagrams
\citep{li2023,li2024} (see also \cref{sec:orient}), and \citet{li2024} note
that transportability over such a class is open.

\emph{Transfer without a known graph} targets other quantities or needs
target data. \citet{magliacane2018} select features with invariant
conditional distributions,
\citet{subbaswamy2020} find a distribution stable to declared shifts from a
learned PAG, \citet{lelova2026} search for s-admissible adjustment sets from
one source and observational target data, and \citet{park2026} bound rewards
in bandits by transportability with a known diagram.

We address both features at once and decide transportability exactly.

\section{Background and Problem Setting}
\label{sec:prelim}

\subsection{Graphical Background}
\label{sec:background}

\paragraph{Graphs.}
A \emph{partially directed graph} $\mathcal{G}$ on nodes $V$ has directed edges
$a\to b$ and undirected edges $a-b$, with at most one edge between two
nodes. It is a \emph{DAG} if every edge is directed and there is no directed
cycle. We write $\pa_{\mathcal{G}}(v)$ and $\sib_{\mathcal{G}}(v)$ for the parents and undirected
neighbours of $v$, and $\adj_{\mathcal{G}}(v)$ for the nodes
adjacent to $v$ by an edge of either type; the subscript is dropped when the
graph is clear. $\An_{\mathcal{G}}(A)$ denotes the ancestors of a set $A$ along directed
paths, including $A$, and descendants are defined dually. A
\emph{v-structure} is an induced subgraph $a\to b\leftarrow c$ with $a$ and
$c$ non-adjacent. For a DAG $\mathcal{D}$ and $X\subseteq V$, $\mathcal{D}_{\overline{X}}$ is $\mathcal{D}$
with the edges into $X$ removed, and $\mathcal{D}-X$ is $\mathcal{D}$ with the nodes of $X$ and
their edges removed. $\mathcal{D}+S$ denotes $\mathcal{D}$ with an
additional node $S$ and edges out of $S$ specified in the text. The
\emph{skeleton} of $\mathcal{G}$ ignores edge directions. A \emph{clique} is a set of
pairwise adjacent nodes, \emph{maximal} if no other node is adjacent to all
of them. An undirected graph is \emph{chordal} if every cycle of length at
least four has an edge between two non-consecutive nodes of the cycle.

\paragraph{d-separation.}
A node on a path is a \emph{collider} if both adjacent edges point into it. In
a DAG, a path is \emph{d-connecting} given $Z$ if every non-collider is
outside $Z$ and every collider is in $\An(Z)$. We write $A\ci B\mid Z$ for
d-separation and $A\nci B\mid Z$ for its negation. Equivalently, $Z$
separates $A$ from $B$ in the moral graph of the subgraph induced by
$\An(A\cup B\cup Z)$ \citep{lauritzen1996}.

\paragraph{Markov equivalence.}
Two DAGs are \emph{Markov equivalent} if and only if they have the same
skeleton and the same v-structures \citep{verma1990}. An edge $a\to b$ of a
DAG $\mathcal{D}$ is \emph{covered} in $\mathcal{D}$ if $\pa_{\mathcal{D}}(b)=\pa_{\mathcal{D}}(a)\cup\{a\}$. Reversing a covered edge
gives a Markov-equivalent DAG, and any two Markov-equivalent DAGs are joined
by a sequence of covered-edge reversals, each reversing an edge on which the
two differ \citep{chickering1995}. A Markov equivalence class is represented
by its \emph{CPDAG}.

\paragraph{Meek's rules and MPDAGs.}
Orientations are propagated with Meek's rules \citep{meek1995}, each of which
orients an undirected edge $a-b$ as $a\to b$:
\begin{itemize}
  \item[R1] if $c\to a$ and $c$ is not adjacent to $b$;
  \item[R2] if $a\to c\to b$;
  \item[R3] if $a-c_1\to b$ and $a-c_2\to b$, with $c_1,c_2$ non-adjacent;
  \item[R4] if $a-c$, $c\to d$ and $d\to b$, with $c$ not adjacent to $b$
    and $a$ adjacent to $d$.
\end{itemize}
\emph{Background knowledge} is a set of edge orientations known to hold in
the true DAG, for example from temporal order, domain knowledge or earlier
experiments; it is assumed consistent, that is, realised by some DAG of the
Markov equivalence class. Adding it to a CPDAG and closing under R1--R4 gives
a \emph{maximally oriented partially directed acyclic graph}
(\emph{MPDAG}) \citep{meek1995,perkovic2017}; a CPDAG is the case without
background knowledge. For a
partially directed graph $\mathcal{G}$, $[\mathcal{G}]$ denotes the set of DAGs it represents. A \emph{bucket} of $\mathcal{G}$ is a
connected component of its undirected edges; the buckets of a CPDAG are
chordal \citep{andersson1997}. A DAG in $[\mathcal{G}]$ can be constructed in
polynomial time \citep{dor1992,wienobst2021}.

\paragraph{d-separation in an MPDAG.}
On a path in an MPDAG $\mathcal{G}$, a node $V_i$ is a \emph{definite non-collider} if
$V_{i-1}\leftarrow V_i$ or $V_i\to V_{i+1}$ is on the path, or if
$V_{i-1}-V_i-V_{i+1}$ with $V_{i-1},V_{i+1}$ non-adjacent; the path is of
\emph{definite status} if every non-endpoint node is a collider or a definite
non-collider. A definite status path is d-connecting given $Z$ if no definite
non-collider on it is in $Z$ and every collider on it has a descendant in
$Z$, and $A\ci_{\mathcal{G}} B\mid Z$ if no definite status path between $A$ and $B$ is
d-connecting \citep{perkovic2017,laplante2025}. This holds if and only if
$A\ci B\mid Z$ in every, equivalently some, DAG of $[\mathcal{G}]$
\citep[Lemma~C.1]{henckel2022}, so it can also be decided in one DAG of
$[\mathcal{G}]$.

\paragraph{Interventions and identifiability.}
For a DAG $\mathcal{D}$ and a positive distribution $p$ that is Markov to $\mathcal{D}$, the
truncated factorisation gives
$p(x_V\mid\doop(x))=\prod_{m\notin X}p(x_m\mid x_{\pa_{\mathcal{D}}(m)})$ evaluated at
$X=x$. Write $e(\mathcal{D},p)$ for $p(y\mid\doop(x),z)$ computed in this way in $\mathcal{D}$
from $p$. The effect is \emph{identifiable} in an MPDAG $\mathcal{G}$ if
$e(\mathcal{D}_1,p)=e(\mathcal{D}_2,p)$ for all $\mathcal{D}_1,\mathcal{D}_2\in[\mathcal{G}]$ and every positive $p$ that is
Markov to the DAGs of $[\mathcal{G}]$; graphical criteria are given by \citet{perkovic2020}
for $Z=\emptyset$ and by \citet{laplante2025} in general. A path
$\langle V_1,\dots,V_m\rangle$ in $\mathcal{G}$ is \emph{possibly causal} if $\mathcal{G}$ has no
edge $V_i\leftarrow V_j$ with $i<j$, and \emph{proper} with respect to $X$
if only $V_1$ is in $X$ \citep{perkovic2017}.

\paragraph{The identification formula and buckets.}
Edges between buckets of an MPDAG $\mathcal{G}$ are directed, and the buckets can be
ordered so that every such edge points forward \citep{perkovic2020}. For
$Z=\emptyset$ and an identifiable effect, \citet{perkovic2020} shows that
\[
  p(y\mid\doop(x))=\int\prod_{i=1}^{r}p\bigl(u_i\mid \pa_{\mathcal{G}}(u_i)\bigr)\,
  d(u\setminus y),
\]
where $U$ is the set of ancestors of $Y$ in the subgraph of $\mathcal{G}$ on
$V\setminus X$, $U_1,\dots,U_r$ are its intersections with the buckets of
$\mathcal{G}$ in such an order, $\pa_{\mathcal{G}}(u_i)$ are the directed parents of $U_i$ in $\mathcal{G}$,
and $X$ is set to $x$. Each bucket enters through a single conditional given
its directed parents, so the formula never needs the orientation of the
undirected edges inside a bucket. \citet{laplante2025} extend this to
conditional effects: buckets whose possible descendants avoid $Z$ keep the
factor $p(u_i\mid\pa_{\mathcal{G}}(u_i))$, the others are conditioned on earlier buckets
and on $z$, and the effect is a ratio of two such expressions. We write $f$
for this formula.

\paragraph{Mechanism changes as switches.}
A change in the mechanism of a node $k$ is represented by a regime indicator,
or \emph{switch}, $S_k\to k$. Its value indexes the mechanism of $k$:
$S_k=s$ means that $k$ follows $\pi^s(x_k\mid x_{\pa(k)})$; the
d-separation statements below do not depend on these values. By rule~1 of the do-calculus, if
$S_k\ci Y\mid X\cup Z$ in $\mathcal{D}_{\overline{X}}+S_k$, then $e(\mathcal{D},\cdot)$ does not
depend on the mechanism of $k$. Selection diagrams add such a node for every
node whose mechanism differs between a source and the target
\citep{bareinboim2012}. Conversely, when $S_k$ is d-connected to $Y$, the
effect depends on the mechanism of $k$ for generic parameters
\citep{meek1995strong}.

\subsection{Problem Setting}
\label{sec:setting}

Throughout this work, we let $\mathcal{D}$ denote a DAG over nodes $V$ that is unknown.
The domains $\pi^0,\pi^1,\dots,\pi^n$ are each induced from $\mathcal{D}$ by an SCM with
assignments $X_v=f^i_v(X_{\pa(v)},\varepsilon^i_v)$, so that
\begin{align*}
  \pi^i(x_V)=\prod_{v\in V} \pi^i\bigl(x_v\mid x_{\pa_{\mathcal{D}}(v)}\bigr).
\end{align*}
$\pi^0$ is the \emph{target} domain and has no data, while
$\pi^1,\dots,\pi^n$ are \emph{source} domains. We want to identify the
conditional interventional distribution $\pi^0(y\mid\doop(x),z)$ in the
target for disjoint node sets $X,Y,Z\subseteq V$. Common conditional
causal effects, such as the conditional average treatment effect, are
functionals of it.

Following \citet{bareinboim2012}, the discrepancy $\Delta_{ij}$ between the
domains $\pi^i$ and $\pi^j$ is the set of nodes at which their mechanisms
differ,
\[
  \Delta_{ij}=\{v\in V:\ \pi^i(x_v\mid x_{\pa_{\mathcal{D}}(v)}) \neq \pi^j(x_v\mid x_{\pa_{\mathcal{D}}(v)})\},
\]
which are assumed to be known, for example from the protocols of the laboratories or hospitals
that produced the data. Two sources may share a protocol for a variable that
the target handles differently; that variable then lies in $\Delta_i$ and
$\Delta_j$ but not in $\Delta_{ij}$, which is why we use pairwise sets. In
general $\Delta_{ij}\subseteq\Delta_i\cup\Delta_j$, since two sources that
both keep the target's mechanism agree.

For each source $\pi^i$ we have the observational distribution and a set of
(hard) interventional distributions $\pi^i(\cdot\mid \doop(X))$ for
$X\in \mathscr{X}$, where $\mathscr{X}$ is the set of intervened subsets.
Causal discovery from the sources' observational and interventional data,
together with any further background knowledge, gives an MPDAG $\GI$ with
$\mathcal{D}\in[\GI]$ \citep{perkovic2017}. We assume that discovery uses the
interventional data fully: every DAG of $[\GI]$ is indistinguishable from $\mathcal{D}$
by observational data and data under interventions on each $X\in\mathscr{X}$
\citep{hauser2012}, so in particular $\GI$ directs every edge with exactly
one endpoint in some $X\in\mathscr{X}$.

\begin{assumption}[Shared DAG]
\label{as:dag}
All domains are SCMs on the same DAG $\mathcal{D}$, with no latent confounding.
\end{assumption}

All distributions are assumed positive. \Cref{as:dag} is the only
assumption used in \cref{sec:transport,sec:poly,sec:ida}; the orientation
step of \cref{sec:orient} also uses the faithfulness assumption
\cref{as:faith}.

\paragraph{Relation to soft interventions.}
Under \cref{as:dag} every domain uses the same DAG, so a mechanism shift at a
node $k$ changes its conditional $\pi_k(x_k\mid x_{\pa_{\mathcal{D}}(k)})$ but not its
parents. Relative to source $i$, source $j$ is therefore a soft intervention
on $\Delta_{ij}$ in the sense of \citet{yang2018}. Two differences remain.
No source is an intervention relative to anything observed, since each
$\Delta_i$ is defined relative to the unobserved target. And the discrepancies
are defined through conditionals, not structural assignments, so they must
be supplied at that level.

\section{Orienting MPDAGs from Pairs of Sources}
\label{sec:orient}

\begin{figure}[H]
\centering
\begin{minipage}[t]{0.32\textwidth}\centering
\begin{tikzpicture}[scale=0.85]
  \node[v] (a) at (1.6,1.5) {$a$};
  \node[v] (c) at (0,0) {$c$};
  \node[v] (l) at (1.6,0) {$\ell$};
  \node[v] (k) at (3.2,0) {$k$};
  \draw[dir] (a) -- (c); \draw[dir] (a) -- (l); \draw[dir] (a) -- (k);
  \draw (c) -- (l); \draw[red] (l) -- (k);
  \node[lab,below=2mm] at (l.south) {$\ell\notin\Delta_{ij}$};
  \node[lab,below=2mm] at (k.south) {$k\in\Delta_{ij}$};
  \path (-0.4,-0.8) rectangle (3.6,1.8);
\end{tikzpicture}
\panel{(a) $\GI$: separated edge $k-\ell$}
\end{minipage}\hfill
\begin{minipage}[t]{0.32\textwidth}\centering
\begin{tikzpicture}[scale=0.85]
  \node[v] (a) at (1.6,1.5) {$a$};
  \node[v] (c) at (0,0) {$c$};
  \node[v] (l) at (1.6,0) {$\ell$};
  \node[v] (k) at (3.2,0) {$k$};
  \node[v] (z) at (3.2,1.5) {$\zeta_{ij}$};
  \node[cbox] at (a) {};
  \node[cbox] at (c) {};
  \draw[dir] (a) -- (c); \draw[dir] (a) -- (l); \draw[dir] (a) -- (k);
  \draw[dir] (c) -- (l); \draw[dir,red] (l) -- (k);
  \draw[lat] (z) -- (k);
  \path (-0.4,-0.8) rectangle (3.6,1.8);
\end{tikzpicture}
\panel{(b) $\ell\rightarrow k$: invariant given $\{a,c\}$}
\end{minipage}\hfill
\begin{minipage}[t]{0.32\textwidth}\centering
\begin{tikzpicture}[scale=0.85]
  \node[v] (a) at (1.6,1.5) {$a$};
  \node[v] (c) at (0,0) {$c$};
  \node[v] (l) at (1.6,0) {$\ell$};
  \node[v] (k) at (3.2,0) {$k$};
  \node[v] (z) at (3.2,1.5) {$\zeta_{ij}$};
  \begin{scope}[on background layer]
    \draw[hl] (z.center) -- (k.center) -- (l.center);
  \end{scope}
  \draw[dir] (a) -- (c); \draw[dir] (a) -- (l); \draw[dir] (a) -- (k);
  \draw[dir] (l) -- (c); \draw[dir,red] (k) -- (l);
  \draw[lat] (z) -- (k);
  \path (-0.4,-0.8) rectangle (3.6,1.8);
\end{tikzpicture}
\panel{(c) $k\rightarrow \ell$: never invariant}
\end{minipage}
\caption{(a)~An MPDAG $\GI$ with a separated edge $k-\ell$. (b),~(c)~The
augmented DAG $\mathcal{D}^{ij}$ for two DAGs of $[\GI]$ that orient $k-\ell$
differently. (b)~If $\ell\to k$, then $\zeta_{ij}\to k\leftarrow\ell$ is a
collider, and $\ell$ is invariant given its parents $\{a,c\}$. (c)~If
$k\to\ell$, the path $\zeta_{ij}\to k\to\ell$ is d-connecting given every
searched $C$, so $\ell$ is never invariant.}
\label{fig:orient}
\end{figure}
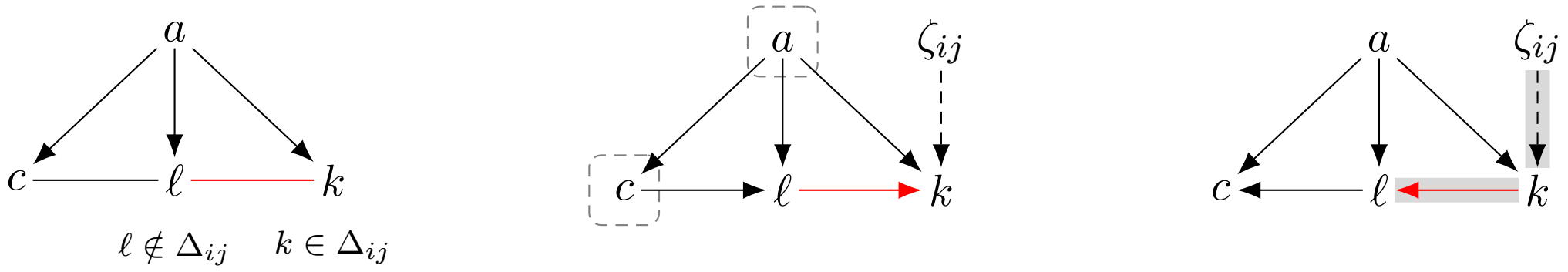

For each pair of sources $i\neq j$, pool their data with a domain indicator
$\zeta_{ij}$, so that $p(v\mid\zeta_{ij}=i)=\pi^i(v)$ and
$p(v\mid\zeta_{ij}=j)=\pi^j(v)$. Unlike a switch, which is never observed and
represents a hypothetical change in the mechanisms of the nodes it points
into, $\zeta_{ij}$ is observed in the pooled data and records the actual
difference between two sources at every node of $\Delta_{ij}$. A node $\ell$
is \emph{invariant} between $i$ and $j$ given $C$ if
$\pi^i(x_\ell\mid x_C)=\pi^j(x_\ell\mid x_C)$, that is,
$X_\ell\ci\zeta_{ij}\mid X_C$ in the pooled distribution. This distribution
is Markov to the augmented DAG
\[
  \mathcal{D}^{ij}=\mathcal{D}+\{\zeta_{ij}\to m: m\in\Delta_{ij}\}
\]
(\cref{fig:orient}(b),~(c)). As in multi-domain causal discovery
\citep{li2023}, we assume the converse, which turns invariances into
information about $\mathcal{D}$; it is used only in this section.

\begin{assumption}[Pooled pairwise faithfulness]
\label{as:faith}
For every pair of sources $i\neq j$, the pooled distribution is faithful to
$\mathcal{D}^{ij}$.
\end{assumption}

\begin{defn}[Separated edge]
\label{def:separated}
An undirected edge $k-\ell$ of $\GI$ is \emph{separated} by the source pair
$(i,j)$ if exactly one of $k,\ell$ lies in $\Delta_{ij}$. 
\end{defn}

\begin{defn}[Orientation rule]
\label{def:orient}
Let $\GI$ be an MPDAG with $\mathcal{D}\in[\GI]$, and let $k-\ell$ be an undirected
edge of $\GI$ separated by $(i,j)$, with $k\in\Delta_{ij}$ and
$\ell\notin\Delta_{ij}$. Test whether $\ell$ is invariant between $i$ and $j$
given $C=\pa_{\GI}(\ell)\cup T$ for every subset
$T\subseteq\sib_{\GI}(\ell)\setminus\{k\}$.
\begin{enumerate}
  \item If $\ell$ is invariant given some such $C$, orient $\ell\to k$.
  \item Otherwise, orient $k\to\ell$.
\end{enumerate}
\end{defn}

Rules 1 and 2 correspond to \cref{fig:orient}(b) and~(c). The rule is the
usual collider test for the unshielded triple $\zeta_{ij}\to k-\ell$ in
$\mathcal{D}^{ij}$, which is a v-structure if and only if some set excluding $k$
separates $\zeta_{ij}$ and $\ell$.

\begin{defn}[$\mathcal{H}$]
\label{def:H}
$\mathcal{H}$ is the MPDAG obtained from $\GI$ by orienting, as in $\mathcal{D}$, every edge
separated by some source pair, and then applying Meek's rules
\citep{meek1995}.
\end{defn}

\Cref{thm:orient} shows that the sources determine $\mathcal{H}$, and no further
orientations.

\begin{theorem}[Soundness and completeness of the orientation rule]
\label{thm:orient}
Under \cref{as:dag,as:faith}, the following hold.
\begin{enumerate}[(a)]
  \item \emph{Soundness.} The orientation rule (\cref{def:orient}) orients
    every separated edge of $\GI$ as in $\mathcal{D}$. Hence $\mathcal{H}$ is determined by the
    source distributions.
  \item \emph{Completeness.} A DAG $\mathcal{D}'\in[\GI]$ admits mechanisms that
    reproduce all source distributions, with $\pi^a=\pi^b$ at every node
    outside $\Delta_{ab}$, and satisfy \cref{as:faith} if and only if
    $\mathcal{D}'\in[\mathcal{H}]$. No edge orientations beyond those of $\mathcal{H}$ are identified.
\end{enumerate}
\end{theorem}

\begin{remark}
\label[remark]{rem:search}
The search over sets $T$ in \cref{def:orient} is needed: as
\cref{fig:search} shows, no single conditioning set reveals all
invariances.

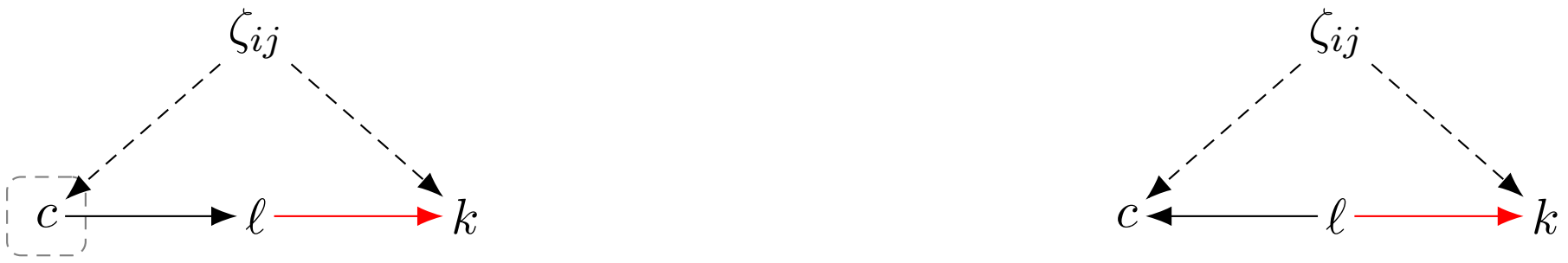
\begin{figure}[H]
\centering
\begin{minipage}[b]{0.45\textwidth}\centering
\begin{tikzpicture}
  \node[v] (c) at (0,0) {$c$};
  \node[v] (l) at (1.6,0) {$\ell$};
  \node[v] (k) at (3.2,0) {$k$};
  \node[v] (z) at (1.6,1.4) {$\zeta_{ij}$};
  \node[cbox] at (c) {};
  \draw[lat] (z) -- (c);
  \draw[lat] (z) -- (k);
  \draw[dir] (c) -- (l);
  \draw[dir,red] (l) -- (k);
  \path (-0.4,-0.4) rectangle (3.6,1.7);
\end{tikzpicture}
\panel{(a) $c\to\ell\to k$: invariant given $\{c\}$ only}
\end{minipage}\hfill
\begin{minipage}[b]{0.45\textwidth}\centering
\begin{tikzpicture}
  \node[v] (c) at (0,0) {$c$};
  \node[v] (l) at (1.6,0) {$\ell$};
  \node[v] (k) at (3.2,0) {$k$};
  \node[v] (z) at (1.6,1.4) {$\zeta_{ij}$};
  \draw[lat] (z) -- (c);
  \draw[lat] (z) -- (k);
  \draw[dir] (l) -- (c);
  \draw[dir,red] (l) -- (k);
  \path (-0.4,-0.4) rectangle (3.6,1.7);
\end{tikzpicture}
\panel{(b) $c\leftarrow\ell\to k$: invariant given $\emptyset$ only}
\end{minipage}
\caption{Two DAGs of $[\GI]$ for the MPDAG $c-\ell-k$, with $\Delta_{ij}=\{c,k\}$. In both, $\ell\to k$
(red), so the orientation rule must find an invariance of $\ell$ given some
$C\subseteq\sib_{\GI}(\ell)\setminus\{k\}=\{c\}$; boxed nodes are conditioned
on. (a)~With $c\to\ell$, $\ell$ is invariant given $\{c\}$, but not given
$\emptyset$, since $\zeta\to c\to\ell$ is open. (b)~With $\ell\to c$, $\ell$ is
invariant given $\emptyset$, but not given $\{c\}$, since conditioning on the
collider $c$ opens $\zeta\to c\leftarrow\ell$. As $\GI$ does not determine
which DAG is true, no single $C$ works for both, and the rule must search over
$C$.}
\label{fig:search}
\end{figure}
\end{remark}

\paragraph{Relation to existing results.}
Our work is related to existing literature in multi-domain causal
discovery along the following lines.
\begin{itemize}
  \item \emph{Encoding of domains.} CD-NOD \citep[Algorithm~2]{huang2020} pools all
    domains with one index, and joint causal inference \citep{mooij2020}
    models several context variables jointly. We pool one pair of sources at
    a time, as the selection nodes of \citet{li2023} and the F-nodes of
    \citet{kocaoglu2019} do, so only faithfulness for each pair is needed
    (\cref{as:faith}).
    \item \emph{Refinement rather than discovery.} These methods learn the
    edges out of the indicators together with the graph, \citet{li2023}
    with latent variables. We take the discrepancies as known and refine a
    given MPDAG $\GI$, which can include background knowledge. Each test
    then decides one separated edge, and what $\GI$ already shows about the
    true DAG narrows the search to the possible parent sets of $\ell$
    (\cref{sec:search}).
  \item \emph{Completeness.} Pairs of sources reveal exactly $\mathcal{H}$
    (\cref{thm:orient}(b)). Its separated edges are those determined by
    interventional Markov equivalence with target $\Delta_{ij}$
    \citep[Theorem~10]{hauser2012}, and $\mathcal{D}^{ij}$ is the augmented
    graph of \citet[Theorem~3.14]{yang2018}, without their conservativeness
    condition.
  \item \emph{Use for transportability.} The sources cannot narrow
    $[\mathcal{H}]$ further, so \cref{sec:transport,sec:poly,sec:ida}
    decide transportability over exactly the DAGs they leave possible, which
    \citet{li2024} note is open for their classes.
\end{itemize}

\subsection{Algorithmic Implementation for Orienting MPDAGs}
\label{sec:search}

In \cref{fig:orient}(b), the conditioning set that reveals the invariance
is the parent set of $\ell$ in the true DAG, and the proof of
\cref{thm:orient} shows this in general. So it suffices to search over the
possible parent sets of $\ell$, which the next lemma restricts to cliques.
It is the clique part of the condition of \citet{fang2020}
(\cref{thm:fanghe}(a)) and goes back to \citet{maathuis2009}.

\begin{lemma}[Parents in an MPDAG]
\label[lemma]{lem:parents}
Let $\GI$ be an MPDAG with $\mathcal{D}\in[\GI]$ and $\ell$ a node. Then
$\pa_{\mathcal{D}}(\ell)=\pa_{\GI}(\ell)\cup T^*$ for a clique $T^*$ of $\sib_{\GI}(\ell)$.
\end{lemma}

\Cref{alg:orient} uses this restriction; \cref{tab:search} compares the
number of invariance tests.

\begin{algorithm}[H]
\caption{Orientation from pairs of sources}
\label{alg:orient}
\begin{algorithmic}[1]
  \REQUIRE MPDAG $\GI$ with $\mathcal{D}\in[\GI]$; pairwise discrepancy sets for sources $\Delta_{ij}$;
    invariance tests between pairs of sources
  \ENSURE $\mathcal{H}$
  \STATE $\mathcal{G}\gets\GI$
  \WHILE{$\mathcal{G}$ has an undirected edge $k-\ell$ and a pair $(i,j)$ with
    $k\in\Delta_{ij}$, $\ell\notin\Delta_{ij}$}
    \STATE choose such $(k,\ell,i,j)$, preferring those where $k$ is the only
      node of $\Delta_{ij}$ in the bucket of $\ell$
    \STATE $P\gets\pa_{\mathcal{G}}(\ell)$, \quad $C^\star\gets\textsc{none}$
    \FORALL[reduced search by \Cref{lem:parents}]{cliques $T$ of $\sib_{\mathcal{G}}(\ell)\setminus\{k\}$, in order of
      increasing size}
      \IF{$\ell$ is invariant between $i$ and $j$ given $P\cup T$}
        \STATE $C^\star\gets P\cup T$; \textbf{break}
      \ENDIF
    \ENDFOR
    \IF{$C^\star=\textsc{none}$}
        \STATE orient $k\to\ell$ \COMMENT{Rule 2 in \cref{def:orient}}
    \ELSE
          \STATE orient $\ell\to k'$ for every $k'\in\sib_{\mathcal{G}}(\ell)\cap\Delta_{ij}$
      with $k'\notin C^\star$  \COMMENT{\cref{def:orient}, Rule 1 for all such $k'$}
    \ENDIF
    \STATE $\mathcal{G}\gets$ closure of $\mathcal{G}$ under Meek's rules
  \ENDWHILE
  \RETURN $\mathcal{G}$
\end{algorithmic}
\end{algorithm}

\begin{proposition}[Correctness of \cref{alg:orient}]
\label[proposition]{prop:alg}
Under \cref{as:dag,as:faith}, every orientation made by
\cref{alg:orient} agrees with $\mathcal{D}$, the algorithm stops after at most as many
rounds as $\GI$ has undirected edges, and it returns $\mathcal{H}$.
\end{proposition}

\begin{remark}[Improvements in the implementation]
\label[remark]{rem:reductions}
\leavevmode
\begin{itemize}
  \item \emph{Cliques only} (\cref{lem:parents}): the bucket parents of
    $\ell$ always form a clique, so the rule tests cliques of
    $\sib_{\mathcal{G}}(\ell)\setminus\{k\}$ rather than all of its subsets.
  \item \emph{Increasing size, stop early}: the search stops at the first
    invariance, so when $\ell$ has few bucket parents the first few tests
    succeed.
  \item \emph{Several edges per test}: one
    invariance orients every undirected neighbour of $\ell$ in $\Delta_{ij}$ outside
    $C$, not just $k$.
  \item \emph{Meek's rules between rounds}: later searches start from a graph
    with more directed edges, so $\pa_{\mathcal{G}}(\ell)$ is larger and $\sib_{\mathcal{G}}(\ell)$
    smaller.
\end{itemize}
In the worst case the number of tests per round is the number of cliques of
$\sib_{\mathcal{G}}(\ell)\setminus\{k\}$, which is exponential in the largest clique
size. No single choice of $C$ avoids the search: the set at which the
invariance appears depends on which DAG of $[\GI]$ is true, and conditioning on all other undirected neighbours
fails when one of them is a common child of $k$ and $\ell$
(\cref{rem:search}).
\end{remark}

\begin{table}[t]
\centering
\small
\begin{tabular}{lrrrrr}
  \toprule
  & & \multicolumn{2}{c}{total tests} & \multicolumn{2}{c}{max tests per MPDAG} \\
  \cmidrule(lr){3-4}\cmidrule(lr){5-6}
  Test setting & separated edges & all subsets & \cref{alg:orient}
    & all subsets & \cref{alg:orient} \\
  \midrule
  random &  4,819 &  8,449 &  5,672 &  95 & 31 \\
  dense  & 21,521 & 53,564 & 29,378 & 258 & 67 \\
  \bottomrule
\end{tabular}
\caption{Invariance tests needed to orient the separated edges of $\GI$, the
undirected edges separated by at least one pair of sources, on 4,000
simulated MPDAGs per test setting. \emph{All subsets} applies
\cref{def:orient} to each separated edge on its own; \cref{alg:orient}
searches only cliques of siblings (\cref{lem:parents}). Totals are over all
MPDAGs of a setting.}
\label{tab:search}
\end{table}

\Cref{tab:search} compares \cref{alg:orient} with applying
\cref{def:orient} to each separated edge on its own, trying
$T\subseteq\sib_{\GI}(\ell)\setminus\{k\}$ in order of increasing size and
stopping at the first invariance. In the \emph{random} setting the DAG has
4--6 nodes with edge probability drawn from $[0.4,0.8]$, and 2--3 sources
with each node in each $\Delta_i$ with probability $0.35$. In the
\emph{dense} setting the DAG is one large chordal bucket on 6--8 nodes plus
an outcome node, with 2--4 sources and each node in each $\Delta_i$ with
probability drawn from $[0.15,0.45]$. $\GI$ is the CPDAG of the DAG with a
random $30\%$ (random) or $20\%$ (dense) of its undirected edges oriented as
in the DAG and closed under Meek's rules; $\Delta_{ij}=\Delta_i\cup\Delta_j$,
and invariance is evaluated as d-separation from $\zeta_{ij}$ in $\mathcal{D}^{ij}$.
On every MPDAG, \cref{alg:orient} returned $\mathcal{H}$, using $0.55$--$0.67$ times
as many tests in total as the separate searches and three to four times
fewer on the worst MPDAG.


\section{Transportability}
\label{sec:transport}
From now on, $\mathcal{H}$ is the MPDAG of \cref{def:H} or a refinement of it by
further background knowledge. Every DAG of $[\mathcal{H}]$ can then reproduce the
sources, so the data cannot narrow $[\mathcal{H}]$ further.

\begin{defn}[Transportability]
\label{def:model}
A \emph{model} is a DAG $\mathcal{D}'\in[\mathcal{H}]$ along with mechanisms
$\{\pi^a(x_m\mid x_{\pa_{\mathcal{D}'}(m)})\}_{a=0,\dots,n;\,m\in V}$ such that $\pi^a(x_m\mid x_{\pa_{\mathcal{D}'}(m)})=\pi^b(x_m\mid x_{\pa_{\mathcal{D}'}(m)})$ whenever
$m\notin \Delta_{ab}$. The effect
$\pi^0(y\mid\doop(x),z)$ is \emph{transportable} if every pair of models
with the same source distributions gives the same target effect.
\end{defn}

Models respect the pairwise sets $\Delta_{ab}$, but these constrain the
target only through $\Delta_{0i}=\Delta_i$; the sets $\Delta_{ij}$ between
sources only restrict which DAGs reproduce the sources, which is already
built into $\mathcal{H}$ (\cref{sec:orient}). The conditions below therefore use only
the $\Delta_i$.

For a node $m$,
let $\clean(m)=\{i\neq 0: m\notin \Delta_i\}$ be the set of sources whose mechanism for
$m$ equals the target's; a source is \emph{clean} for a set if it is clean
for each of its nodes. A node $m$ is \emph{sourceless} if $\clean(m)=\emptyset$,
that is, if it lies in every $\Delta_i$.

If $\mathcal{D}'\in[\mathcal{H}]$ were the true DAG, every node with a clean source would have
that source's mechanism in the target. This partial reconstruction is the
\emph{candidate target} $T_{\mathcal{D}'}$, the distribution that factorises along
$\mathcal{D}'$ with
\[
  T_{\mathcal{D}'}\bigl(x_m\mid x_{\pa_{\mathcal{D}'}(m)}\bigr)
  =\pi^a\bigl(x_m\mid x_{\pa_{\mathcal{D}'}(m)}\bigr)=\pi^0\bigl(x_m\mid x_{\pa_{\mathcal{D}'}(m)}\bigr)
  \qquad\text{for any } a\in\clean(m),
\]
which does not depend on the choice of $a$ (\cref{lem:reproduce}).
Sourceless nodes are left unconstrained. We seek conditions under which
$e(\mathcal{D}',T_{\mathcal{D}'})$ is the same for every $\mathcal{D}'\in[\mathcal{H}]$ and every choice of
mechanisms at sourceless nodes.

\begin{defn}[Relevance]
\label{def:relevance}
For a node $k$ and a DAG $\mathcal{D}'\in [\mathcal{H}]$, add a switch $S_k\to k$. Then $k$ is
\emph{relevant in $\mathcal{D}'$} if $S_k\nci Y\mid X\cup Z$ in $\mathcal{D}'_{\overline{X}}+S_k$.
Let $R$ be the set of nodes relevant in at least one $\mathcal{D}'\in[\mathcal{H}]$.
\end{defn}

By rule~1 of the do-calculus, changing the mechanism of a node that is not
relevant in $\mathcal{D}'$ does not change the effect computed in $\mathcal{D}'$; this is the
s-admissibility test of \citet{bareinboim2012} for a single switch. So if
every node of $R$ has a clean source, sourceless nodes are irrelevant and
their mechanisms do not matter. If the effect is also identifiable in $\mathcal{H}$,
then $e(\mathcal{D},p)=e(\mathcal{D}',p)$ for all $\mathcal{D},\mathcal{D}'\in[\mathcal{H}]$ and a given $p$
\citep{laplante2025}, so $e(\mathcal{D},T_{\mathcal{D}})=e(\mathcal{D}',T_{\mathcal{D}})$. It remains to compare
$e(\mathcal{D}',T_{\mathcal{D}})$ with $e(\mathcal{D}',T_{\mathcal{D}'})$.

\paragraph{Mixing sources inside a bucket.} In the identification formula of
\citet{perkovic2020}, a bucket $B$ enters through
$\pi^0(b\mid\pa_{\mathcal{H}}(B))$. If one source $i$ is clean for all of $B$, this
equals $\pi^i(b\mid\pa_{\mathcal{H}}(B))$. Otherwise it must be built node by node
as $\prod_{v\in B}\pi^0(x_v\mid x_{\pa_{\mathcal{D}}(v)})$ for some $\mathcal{D}\in[\mathcal{H}]$, with
factors from different sources, and the result can depend on $\mathcal{D}$
(\cref{ex:mixing}).

Any two DAGs of $[\mathcal{H}]$ are joined by covered-edge reversals
\citep{chickering1995}, so let $\mathcal{D}'$ be $\mathcal{D}$ with one covered edge $u\to v$,
with shared parents $P$, reversed. Then $T_{\mathcal{D}}$ and $T_{\mathcal{D}'}$ differ only in
the pair $(u,v)$: for $a\in\clean(u)$ and $b\in\clean(v)$,
\[
  T_{\mathcal{D}}(u,v\mid P)=\pi^a(u\mid P)\,\pi^b(v\mid u,P),
  \qquad
  T_{\mathcal{D}'}(u,v\mid P)=\pi^b(v\mid P)\,\pi^a(u\mid v,P).
\]
These agree if $a=b$ is possible. If $u$ and $v$ have no common clean
source, they differ in general, but the effect is unaffected as long as
neither $u$ nor $v$ is relevant in $\mathcal{D}$ or $\mathcal{D}'$.
The next definition describes when this fails.

\begin{defn}[Covered-edge witness]
\label{def:witness}
An undirected edge $u-v$ of $\mathcal{H}$ is \emph{label-crossing} if $\clean(u)$ and
$\clean(v)$ are non-empty and disjoint. A \emph{covered-edge witness} is a
DAG $\mathcal{D}\in[\mathcal{H}]$ such that, at some label-crossing edge $u-v$,
\begin{enumerate}
  \item[(W1)] the edge between $u$ and $v$ is covered in $\mathcal{D}$ (in either
    direction); and
  \item[(W2)] $u$ or $v$ is relevant in $\mathcal{D}$, or in the DAG $\mathcal{D}^{\rev}$
    obtained from $\mathcal{D}$ by reversing that edge.
\end{enumerate}
We then call $\mathcal{D}$ a witness at $u-v$.
\end{defn}

\begin{remark}[Separated vs label-crossing edges]
\label[remark]{rem:labelsep}
No edge is both separated and label-crossing: separated edges are directed
in $\mathcal{H}$, whereas label-crossing edges are undirected by definition. For the
pair of clean sources involved, this can also be seen directly. Let $u-v$ be
label-crossing, with $a\in\clean(u)$ and $b\in\clean(v)$. Disjointness gives
$u\in\Delta_b\setminus\Delta_a$ and $v\in\Delta_a\setminus\Delta_b$. A node
in $\Delta_a\setminus\Delta_b$ has $\pi^a\neq\pi^0=\pi^b$, so both $u$ and
$v$ lie in $\Delta_{ab}$, and the pair $(a,b)$ does not separate $u-v$.
\end{remark}

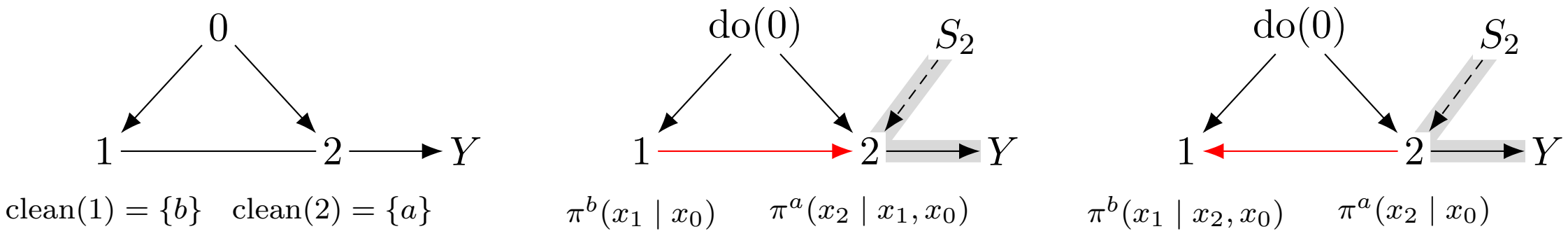
\begin{figure}[H]
\centering
\begin{minipage}[b]{0.32\textwidth}\centering
\begin{tikzpicture}[scale=0.9]
  \node[v] (0) at (1.2,1.3) {$0$};
  \node[v] (1) at (0,0) {$1$};
  \node[v] (2) at (2.4,0) {$2$};
  \node[v] (y) at (3.8,0) {$Y$};
  \draw[dir] (0) -- (1); \draw[dir] (0) -- (2); \draw[dir] (2) -- (y);
  \draw (1) -- (2);
  \node[lab,below=2mm] at (1.south) {$\clean(1)=\{b\}$};
  \node[lab,below=2mm] at (2.south) {$\clean(2)=\{a\}$};
  \path (-1.0,-0.9) rectangle (4.2,1.6);
\end{tikzpicture}
\panel{(a) $\mathcal{H}$}
\end{minipage}\hfill
\begin{minipage}[b]{0.32\textwidth}\centering
\begin{tikzpicture}[scale=0.9]
  \node[v] (0) at (1.2,1.3) {$\doop(0)$};
  \node[v] (1) at (0,0) {$1$};
  \node[v] (2) at (2.4,0) {$2$};
  \node[v] (y) at (3.8,0) {$Y$};
  \node[v] (s) at (3.3,1.2) {$S_2$};
  \begin{scope}[on background layer]
    \draw[hl] (s.center) -- (2.center) -- (y.center);
  \end{scope}
  \draw[lat] (s) -- (2);
  \draw[dir] (0) -- (1); \draw[dir] (0) -- (2); \draw[dir] (2) -- (y);
  \draw[dir,red] (1) -- (2);
  \node[lab,below=2mm] at (1.south) {$\pi^b(x_1\mid x_0)$};
  \node[lab,below=2mm] at (2.south) {$\pi^a(x_2\mid x_1,x_0)$};
  \path (-1.0,-0.9) rectangle (4.2,1.6);
\end{tikzpicture}
\panel{(b) $1\to 2$}
\end{minipage}\hfill
\begin{minipage}[b]{0.32\textwidth}\centering
\begin{tikzpicture}[scale=0.9]
  \node[v] (0) at (1.2,1.3) {$\doop(0)$};
  \node[v] (1) at (0,0) {$1$};
  \node[v] (2) at (2.4,0) {$2$};
  \node[v] (y) at (3.8,0) {$Y$};
  \node[v] (s) at (3.3,1.2) {$S_2$};
  \begin{scope}[on background layer]
    \draw[hl] (s.center) -- (2.center) -- (y.center);
  \end{scope}
  \draw[lat] (s) -- (2);
  \draw[dir] (0) -- (1); \draw[dir] (0) -- (2); \draw[dir] (2) -- (y);
  \draw[dir,red] (2) -- (1);
  \node[lab,below=2mm] at (1.south) {$\pi^b(x_1\mid x_2,x_0)$};
  \node[lab,below=2mm] at (2.south) {$\pi^a(x_2\mid x_0)$};
  \path (-1.0,-0.9) rectangle (4.2,1.6);
\end{tikzpicture}
\panel{(c) $2\to 1$}
\end{minipage}
\caption{Covered-edge witness (\cref{ex:mixing}), with $X=\{0\}$.
(a)~In $\mathcal{H}$ the edge $1-2$ is undirected and label-crossing: $\clean(1)=\{b\}$
and $\clean(2)=\{a\}$. (b),~(c)~$\mathcal{D}_{\overline{0}}+S_2$ and
$\mathcal{D}^{\rev}_{\overline{0}}+S_2$, in both of which $1-2$ is covered, with each
node's mechanism taken from its clean source; the two products differ in
general.}
\label{fig:mixing}
\end{figure}

\begin{example}[A covered-edge witness]
\label{ex:mixing}
Let $\mathcal{H}$ be the MPDAG in \cref{fig:mixing}(a), with
$\Delta_a=\{1\}$ and $\Delta_b=\{2\}$; we write $\pi(y\mid x_2)$ for the mechanism
of $Y$, which every domain shares. The edge $1-2$ is label-crossing and covered
in the DAG $\mathcal{D}=$
\igraph{\node(a)at(0,0){$1$}; \node(l)at(2,0){$2$}; \node(k)at(3.5,0){$Y$};
  \node(c)at(1,1){$0$};
  \draw[->](a)--(l); \draw[->](c)--(l); \draw[->](c)--(a);\draw[->](l)--(k);}
of $[\mathcal{H}]$ (\cref{fig:mixing}(b)). For the query $\pi^0(y\mid\doop(x_0))$:
\begin{itemize}
  \item under $1\to 2$ the candidate target gives
    $\iint\pi^b(x_1\mid x_0)\,\pi^a(x_2\mid x_1,x_0)\,\pi(y\mid x_2)\,dx_1\,dx_2$.
  \item under $2\to 1$ it gives $\int\pi^a(x_2\mid x_0)\,\pi(y\mid x_2)\,dx_2$.
\end{itemize}
These differ in general, so the effect is not transportable, although it is
identifiable in $\mathcal{H}$ and every node has a clean source. The switch $S_2$ is
d-connected to $Y$ given $X\cup Z$, so $2$ is relevant in $\mathcal{D}$ and in
$\mathcal{D}^{\rev}$, and both are covered-edge witnesses.
\end{example}

The three conditions are necessary and sufficient for transportability.

\begin{theorem}[Transportability]
\label{thm:transport}
Under \cref{as:dag} and positivity, the effect
$\pi^0(y\mid\doop(x),z)$ is transportable if and only if:
\begin{enumerate}
  \item[(i)] it is identifiable in $\mathcal{H}$ \citep{laplante2025};
  \item[(ii)] every node of $R$ has a clean source; and
  \item[(iii)] there is no covered-edge witness.
\end{enumerate}
\end{theorem}

\begin{corollary}[Transport formula]
\label[corollary]{cor:formula}
Under (i), (ii) and (iii),
\[
  \pi^0(y\mid\doop(x),z)=f(T_{\mathcal{D}'})
\]
for any single $\mathcal{D}'\in[\mathcal{H}]$, where $f$ is the identification formula of
\citet{laplante2025} and the mechanisms of sourceless nodes are taken from
any source.
\end{corollary}


\begin{example}[Different clean sources inside one bucket]
\label{ex:pieces}
Let $\mathcal{H}$ be the MPDAG in \Cref{fig:pieces}(a). Source $a$ is clean for $k_1$, $w$ and $t$, and source $b$
for $w'$ and $k_2$, so $w-w'$ is label-crossing; $Y$ lies in no
$\Delta_i$, with mechanism $\pi(y\mid k_1,k_2,x)$. The query is
$\pi^0(y\mid\doop(x),w,w')$, with $Z=\{w,w'\}$.

Write $\mathcal{D}_n$ for a DAG in \([\mathcal{H}]\) rooted at $n$; for example, $\mathcal{D}_w$ has
$w\to k_1$, $w\to t$, $w\to w'$ and $w'\to k_2$, see \Cref{fig:pieces}(b). Root $k_1$ gives two DAGs,
one for each orientation of $t-w$, and every other root forces $w\to t$, so
$[\mathcal{H}]$ has five DAGs.
\begin{itemize}
  \item \emph{No witness.} The edge $w-w'$ is covered only in $\mathcal{D}_w$ and
    $\mathcal{D}_{w'}$, with shared parents $P=\{X\}$. In $\mathcal{D}_{k_1}$ the node $k_1$ is
    a parent of $w$ but not of $w'$, and similarly in $\mathcal{D}_{k_2}$ (see \Cref{fig:pieces}(c)). In
    $\mathcal{D}_w$ and $\mathcal{D}_{w'}$ neither endpoint is relevant: every path from $S_w$
    or $S_{w'}$ to $Y$ passes through $w$, $w'$ or $X$ as a conditioned
    non-collider (see \Cref{fig:pieces}(b)). Every edge at $X$ is directed, so (i) holds, and every
    node has a clean source, so the effect is transportable
    (\cref{thm:transport}).
  \item \emph{The formula.} The bucket $B=\{k_1,k_2,t,w,w'\}$ has parent
    $X$, and its nodes have different clean sources. By \cref{cor:formula}
    any $\mathcal{D}'\in[\mathcal{H}]$ can be used; take $\mathcal{D}'=\mathcal{D}_w$ and write
\begin{align*}
  p&=\pi^a(w\mid x)\,\pi^b(w'\mid w,x),\\
  r&=\pi^a(k_1\mid w,x)\,\pi^a(t\mid k_1,w,x)\,\pi^b(k_2\mid w',x),
\end{align*}
so that $T_{\mathcal{D}_w}(x_B\mid x)=p\,r$. Then
\begin{align*}
  \pi^0(y\mid\doop(x),w,w')
  &=\frac{\int T_{\mathcal{D}_w}(x_B\mid x)\,\pi(y\mid k_1,k_2,x)\,dk_1\,dt\,dk_2}
         {\int T_{\mathcal{D}_w}(x_B\mid x)\,dk_1\,dt\,dk_2}\\
  &=\frac{p\int r\,\pi(y\mid k_1,k_2,x)\,dk_1\,dt\,dk_2}
         {p\int r\,dk_1\,dt\,dk_2}\\
  &=\int r\,\pi(y\mid k_1,k_2,x)\,dk_1\,dt\,dk_2\\
  &=\iint\pi(y\mid k_1,k_2,x)\,\pi^a(k_1\mid w,x)\,\pi^b(k_2\mid w',x)\,
     dk_1\,dk_2 .
\end{align*}
The pair factor $p$ does not involve $k_1$, $t$ or $k_2$, so it cancels;
the denominator then equals $\int r=1$; and $t$ integrates out, since
$\pi(y\mid k_1,k_2,x)$ does not depend on it.
Despite the mixing of sources in the bucket, the result does not depend on
the DAG of $[\mathcal{H}]$ used, as \cref{thm:transport} guarantees.
  \item \emph{A witness.} With $Z=\{w\}$ instead, $w'$ is relevant in
    $\mathcal{D}_w$, through $S_{w'}\to w'\to k_2\to Y$ (see \Cref{fig:pieces}(d)). So $\mathcal{D}_w$ is a witness, and
    the effect is not transportable.
\end{itemize}

\end{example}

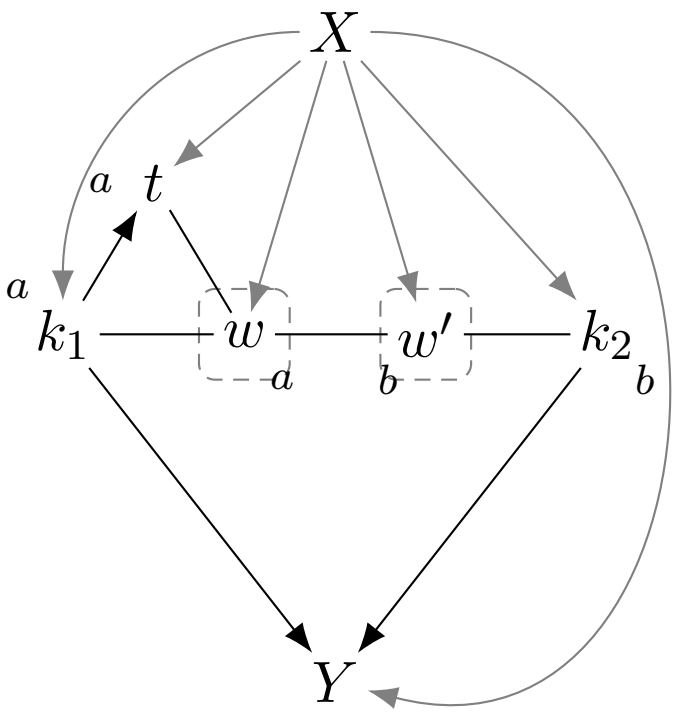
\begin{figure}[t]
\centering
\tikzset{xe/.style={-{Latex[length=2mm]},gray}}
\newcommand{\basenodes}{%
  \node[v] (k1) at (0,0) {$k_1$};
  \node[v] (w) at (1.2,0) {$w$};
  \node[v] (w2) at (2.4,0) {$w'$};
  \node[v] (k2) at (3.6,0) {$k_2$};
  \node[v] (t) at (0.6,1.0) {$t$};
  \node[v] (y) at (1.8,-2.3) {$Y$};
  \node[v] (x) at (1.8,2.0) {$X$};}
\newcommand{\xedges}{%
  \draw[xe] (x) to[out=180,in=90] (k1);
  \draw[xe] (x) -- (t); \draw[xe] (x) -- (w); \draw[xe] (x) -- (w2);
  \draw[xe] (x) -- (k2);
  \draw[xe] (x) .. controls (4.8,2.0) and (4.5,-3.0) .. (y);
  \path (-0.4,-2.7) rectangle (4.6,2.3);}
\begin{minipage}[b]{0.48\textwidth}\centering
\begin{tikzpicture}
  \basenodes
  \node[cbox] at (w) {};
  \node[cbox] at (w2) {};
  \xedges
  \draw[dir] (k1) -- (y); \draw[dir] (k2) -- (y); \draw[dir] (k1) -- (t);
  \draw (k1) -- (w) -- (w2) -- (k2); \draw (t) -- (w);
  \node[lab] at ([xshift=-3mm,yshift=3mm]k1) {$a$};
  \node[lab] at ([xshift=2.5mm,yshift=-3mm]w) {$a$};
  \node[lab] at ([xshift=-3.5mm]t) {$a$};
  \node[lab] at ([xshift=-2.5mm,yshift=-3mm]w2) {$b$};
  \node[lab] at ([xshift=2.5mm,yshift=-3mm]k2) {$b$};
\end{tikzpicture}
\panel{(a) $\mathcal{H}$, $Z=\{w,w'\}$, clean sources beside nodes}
\end{minipage}\hfill
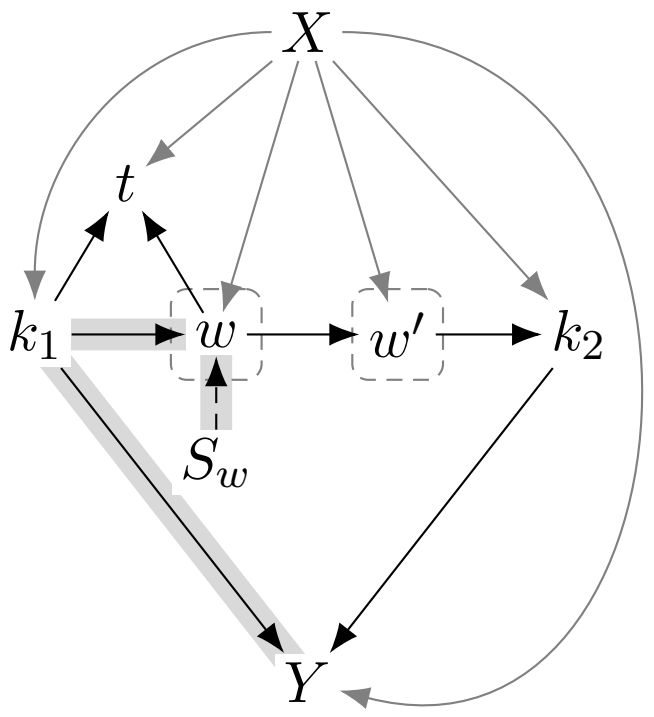
\begin{minipage}[b]{0.48\textwidth}\centering
\begin{tikzpicture}
  \basenodes
  \node[cbox] at (w) {};
  \node[cbox] at (w2) {};
  \xedges
  \draw[dir] (k1) -- (y); \draw[dir] (k2) -- (y); \draw[dir] (k1) -- (t);
  \draw[dir] (w) -- (k1); \draw[dir] (w) -- (t);
  \draw[dir,red] (w) -- (w2); \draw[dir] (w2) -- (k2);
\end{tikzpicture}
\panel{(b) $\mathcal{D}_w$: (W1) holds, not (W2), not a witness}
\end{minipage}

\bigskip
\begin{minipage}[b]{0.48\textwidth}\centering
\begin{tikzpicture}
  \basenodes
  \node[cbox] at (w) {};
  \node[cbox] at (w2) {};
  \node[v] (s) at (1.2,-0.85) {$S_w$};
  \begin{scope}[on background layer]
    \draw[hl] (s.center) -- (w.center) -- (k1.center) -- (y.center);
  \end{scope}
  \xedges
  \draw[dir] (k1) -- (y); \draw[dir] (k2) -- (y); \draw[dir] (k1) -- (t);
  \draw[dir] (k1) -- (w); \draw[dir] (w) -- (t);
  \draw[dir] (w) -- (w2); \draw[dir] (w2) -- (k2);
  \draw[lat] (s) -- (w);
\end{tikzpicture}
\panel{(c) $\mathcal{D}_{k_1}$: (W2) holds, not (W1), not a witness}
\end{minipage}\hfill
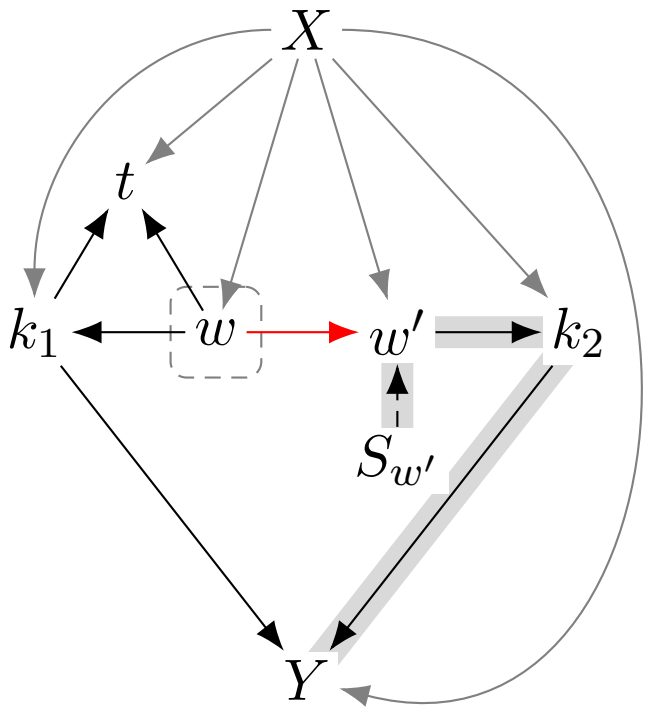
\begin{minipage}[b]{0.48\textwidth}\centering
\begin{tikzpicture}
  \basenodes
  \node[cbox] at (w) {};
  \node[v] (s) at (2.4,-0.85) {$S_{w'}$};
  \begin{scope}[on background layer]
    \draw[hl] (s.center) -- (w2.center) -- (k2.center) -- (y.center);
  \end{scope}
  \xedges
  \draw[dir] (k1) -- (y); \draw[dir] (k2) -- (y); \draw[dir] (k1) -- (t);
  \draw[dir] (w) -- (k1); \draw[dir] (w) -- (t);
  \draw[dir,red] (w) -- (w2); \draw[dir] (w2) -- (k2);
  \draw[lat] (s) -- (w2);
\end{tikzpicture}
\panel{(d) Let $Z=\{w\}$, \(\mathcal{D}_{w}\): (W1) and (W2) hold, witness}
\end{minipage}
\caption{\Cref{ex:pieces}, with $Z=\{w,w'\}$; the intervened node $X$. (a)~$\mathcal{H}$, with the clean source of
each node, the undirected label-crossing edge $w-w'$, and the background
knowledge $k_1\to t$. (b)~In $\mathcal{D}_w$ the edge $w\to w'$ is covered, but $S_w$
and $S_{w'}$ are d-separated from $Y$ given $X\cup\{w,w'\}$, so neither
endpoint is relevant; the same holds in $\mathcal{D}_{w'}$. (c)~In one of the two DAGs
$\mathcal{D}_{k_1}$, $w$ is relevant through $S_w\to w\leftarrow k_1\to Y$, but
$w-w'$ is not covered in $\mathcal{D}_{k_1}$, since $k_1$ is a parent of $w$ and not
of $w'$. (d)~With $Z=\{w\}$, $w'$ is relevant in $\mathcal{D}_w$ through
$S_{w'}\to w'\to k_2\to Y$, so $\mathcal{D}_w$ is a covered-edge witness.}
\label{fig:pieces}
\end{figure}
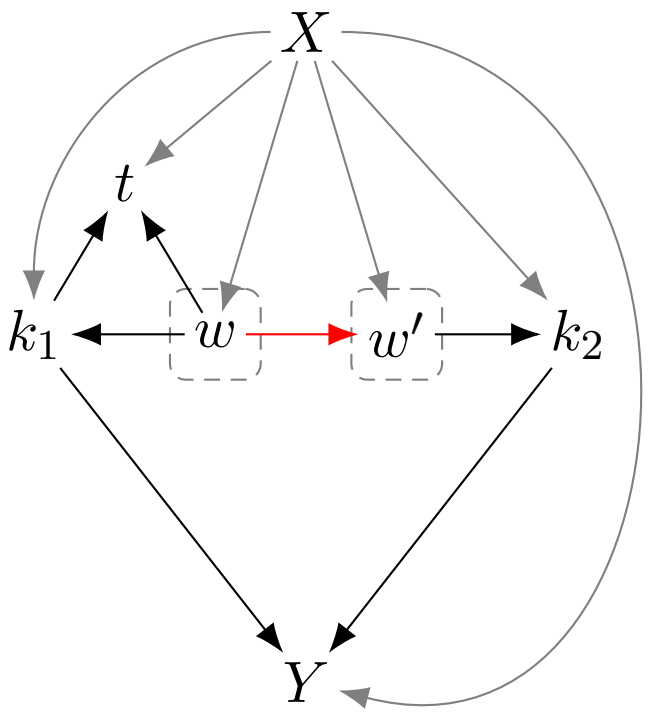
\begin{remark}[The formula depends on $\mathcal{D}'$, its value does not]
\label[remark]{rem:formula}
The form of $f(T_{\mathcal{D}'})$ depends on $\mathcal{D}'$, since Markov equivalent DAGs can
give different candidate targets (\cref{ex:mixing}), but by
\cref{thm:transport} its value does not. The same holds for the
identification formula of \citet{laplante2025}, whose form depends on
choices such as the order of the buckets. One $\mathcal{D}'\in[\mathcal{H}]$ can be found in
polynomial time \citep{dor1992,wienobst2021}.
\end{remark}

\section{A Test for Transportability in MPDAGs}
\label{sec:poly}

Conditions (ii) and (iii) of \cref{thm:transport} quantify over the possibly
exponentially many DAGs of $[\mathcal{H}]$. We decide them on $\mathcal{H}$ directly, in two
steps. First, relevance and the witness condition depend on a DAG only
through the parents of the switched nodes, so each is a d-separation in a
\emph{switch MPDAG}, one for each parent set that $[\mathcal{H}]$ allows
(\cref{sec:poly-dsep}). Second, both are monotone in these parent sets, so
only the smallest or the largest sets need testing (\cref{sec:poly-test}).
Readers interested only in applying the test can skip to \cref{thm:test}
and its example in \cref{fig:test}, after reading \cref{thm:fanghe}, the
definition of switch MPDAGs (\cref{def:switchmpdag}) and $S^*_K$
(\cref{lem:unions}). Throughout, $\pa$, $\sib$ and $\adj$ refer to
$\mathcal{H}$, and $\ci_{\mathcal{G}}$ is d-separation referring to the MPDAG $\mathcal{G}$
(\cref{sec:background}).

\subsection{Relevance and Witnesses as d-Separations}
\label{sec:poly-dsep}

Relevance concerns the parents of a single node $k$, and a witness the
shared parents of the endpoints of an edge $u-v$ of $\mathcal{H}$ in a DAG of $[\mathcal{H}]$
in which it is covered. We treat both at
once: let $W$ be either a single node $\{k\}$ or the two endpoints $\{u,v\}$ of
an undirected edge of $\mathcal{H}$, and write $\pa(W)=\bigcup_{w\in W}\pa(w)$,
$\adj(W)=\bigcup_{w\in W}\adj(w)\setminus W$, $\sib(W)=\bigcap_{w\in W}\sib(w)\setminus W$
for the common undirected neighbours. Since the edge
inside $W$ is undirected, $\pa(W)$ is disjoint from $W$.

\begin{figure}[t]
\centering
\begin{minipage}[b]{0.45\textwidth}\centering
\begin{tikzpicture}
  \node[v] (u) at (0,0) {$u$};
  \node[v] (v) at (2.4,0) {$v$};
  \node[v] (q) at (1.2,1.8) {$q$};
  \node[v] (s) at (1.2,0.65) {$s$};
  \draw (u) -- (v); \draw (q) -- (u);
  \draw[dir] (q) -- (v); \draw[dir] (q) -- (s);
  \draw (s) -- (u); \draw (s) -- (v);
  \node[lab,align=center] at (1.2,-0.75)
    {$\pa(W)=\{q\}$,\quad $\sib(W)=\{s\}$\\ $\mathscr{P}(W)$: $\emptyset$, $\{s\}$};
  \path (-0.4,-1.2) rectangle (2.8,2.1);
\end{tikzpicture}
\panel{(a) a forced shared parent}
\end{minipage}\hfill
\begin{minipage}[b]{0.45\textwidth}\centering
\begin{tikzpicture}
  \node[v] (u) at (0,0) {$u$};
  \node[v] (v) at (2.4,0) {$v$};
  \node[v] (c) at (1.2,1.8) {$c$};
  \node[v] (s) at (1.2,0.65) {$s$};
  \draw (u) -- (v); \draw (c) -- (u); \draw (c) -- (v);
  \draw[dir,red] (c) -- (s);
  \draw (s) -- (u); \draw (s) -- (v);
  \node[lab,align=center] at (1.2,-0.75)
    {$\pa(W)=\emptyset$,\quad $\sib(W)=\{c,s\}$\\ $\mathscr{P}(W)$: $\emptyset$, $\{c\}$, $\{c,s\}$};
  \path (-0.4,-1.2) rectangle (2.8,2.1);
\end{tikzpicture}
\panel{(b) $\{s\}\notin\mathscr{P}(W)$}
\end{minipage}

\bigskip
\begin{minipage}[b]{0.45\textwidth}\centering
\begin{tikzpicture}
  \node[v] (u) at (0,0) {$u$};
  \node[v] (v) at (2.4,0) {$v$};
  \node[v] (q) at (1.2,1.8) {$q$};
  \node[v] (s) at (1.2,0.65) {$s$};
  \draw (u) -- (v);
  \draw[dir,red] (q) -- (u);
  \draw[dir] (q) -- (v); \draw[dir] (q) -- (s);
  \draw[dir,red] (u) -- (s); \draw[dir,red] (v) -- (s);
  \path (-0.4,-0.5) rectangle (2.8,2.1);
\end{tikzpicture}
\panel{(c) $\mathcal{H}\langle W,\emptyset\rangle$ for (a)}
\end{minipage}\hfill
\begin{minipage}[b]{0.45\textwidth}\centering
\begin{tikzpicture}
  \node[v] (u) at (0,0) {$u$};
  \node[v] (v) at (2.4,0) {$v$};
  \node[v] (c) at (1.2,1.8) {$c$};
  \node[v] (s) at (1.2,0.65) {$s$};
  \draw (u) -- (v);
  \draw[dir,red] (c) -- (u); \draw[dir,red] (c) -- (v);
  \draw[dir] (c) -- (s);
  \draw[dir,red] (u) -- (s); \draw[dir,red] (v) -- (s);
  \path (-0.4,-0.5) rectangle (2.8,2.1);
\end{tikzpicture}
\panel{(d) $\mathcal{H}\langle W,\{c\}\rangle$ for (b)}
\end{minipage}
\caption{Possible parent sets $\mathscr{P}(W)$ for an edge $W=\{u,v\}$, in
two MPDAGs on four nodes. (a)~$q\to v$ is forced, so $q$ is a shared parent
in every DAG of $[\mathcal{H}]$ in which $u-v$ is covered, and $s$ is the only common undirected
neighbour; both subsets of $\sib(W)$ are in $\mathscr{P}(W)$.
(b)~$\{s\}\notin\mathscr{P}(W)$: $c$ is adjacent to $u$, lies outside
$\{s\}\cup\pa(W)$, and points into $s$ (red); with $c$ added,
$\{c,s\}\in\mathscr{P}(W)$.
(c),~(d)~$\mathcal{H}\langle W,S\rangle$ for $S=\emptyset$ in (a) and $S=\{c\}$ in (b).
The edges oriented by the construction are red: edges from $\pa(W)\cup S$
point into $W$ ($q$ in (c), $c$ in (d)), all other edges at $W$ point out
of it, and $u-v$ stays undirected. Meek's rules orient nothing further.}
\label{fig:locvalid}
\end{figure}
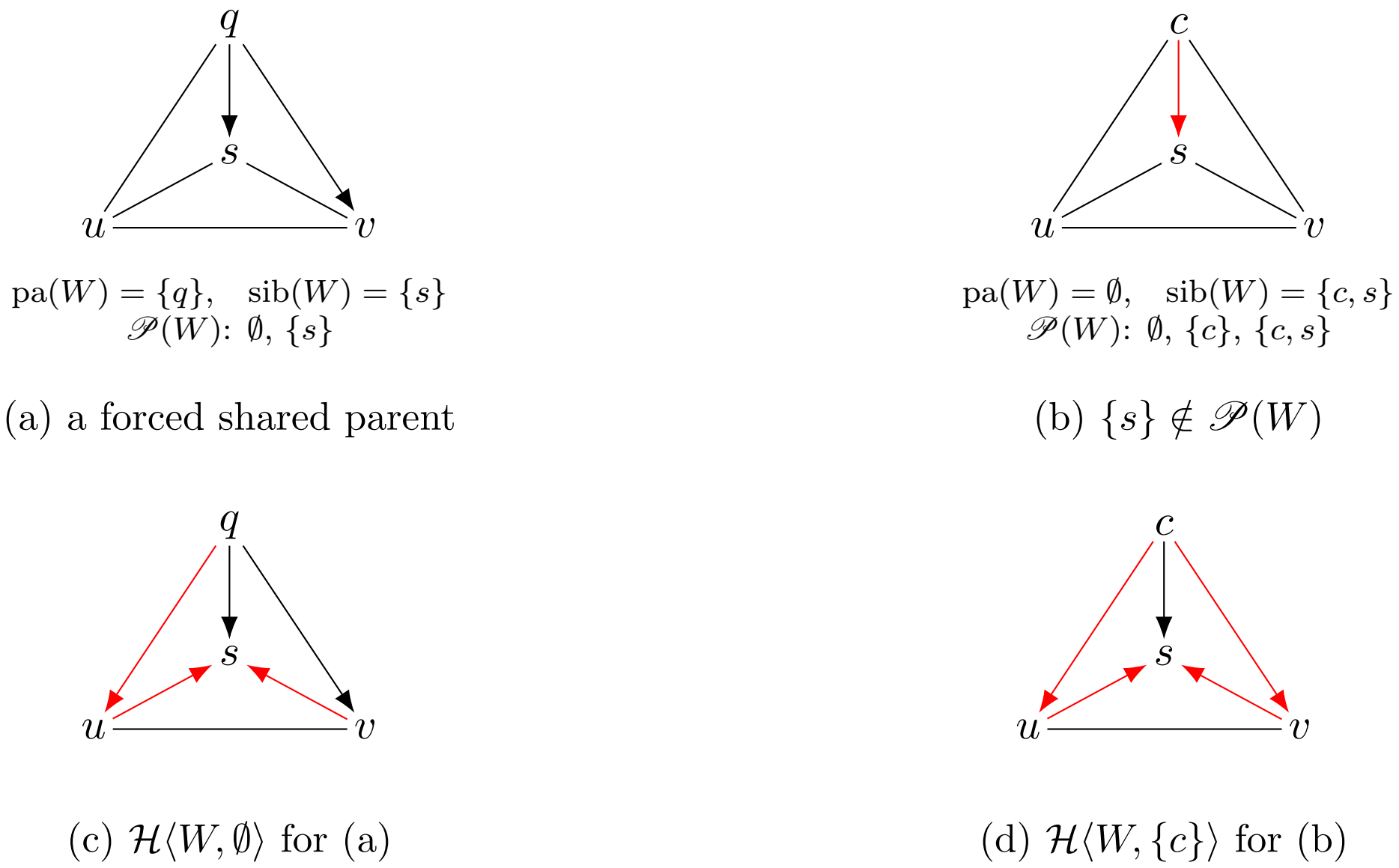

\textbf{Parent sets.} Let $\mathscr{P}(W)$ be the collection of sets
$S\subseteq\sib(W)$ for which some $\mathcal{D}\in[\mathcal{H}]$ has
$\pa_{\mathcal{D}}(w)\setminus W=\pa(W)\cup S$ for every $w\in W$: for $W=\{k\}$,
$\pa_{\mathcal{D}}(k)=\pa(k)\cup S$; for $W=\{u,v\}$, $u-v$ is covered in $\mathcal{D}$ with
shared parents $\pa(W)\cup S$. We write $\mathscr{P}(k)$ for
$\mathscr{P}(\{k\})$. Let $\mathcal{H}\langle W,S\rangle$ be the closure under Meek's
rules of $\mathcal{H}$ with each undirected edge between $w\in W$ and $c\notin W$
oriented $c\to w$ if $c\in\pa(W)\cup S$, and $w\to c$ otherwise; an edge
inside $W$ stays undirected (\cref{fig:locvalid}(c),~(d)).

\begin{proposition}[Possible parent sets]
\label[proposition]{thm:fanghe}
Let $S\subseteq\sib(W)$.
\begin{enumerate}[(a)]
  \item $S\in\mathscr{P}(W)$ if and only if $S$ is a clique and there are no
    $c\in\adj(W)\setminus(S\cup\pa(W))$ and $s\in S$ with $c\to s$ in
    $\mathcal{H}$.
  \item If $S\in\mathscr{P}(W)$, then $\mathcal{H}\langle W,S\rangle$ is an
    MPDAG, and $[\mathcal{H}\langle W,S\rangle]$ is the set of
    $\mathcal{D}\in[\mathcal{H}]$ with $\pa_{\mathcal{D}}(w)\setminus W=\pa(W)\cup S$
    for every $w\in W$.
\end{enumerate}
\end{proposition}

For $W=\{k\}$, (a) is Theorem~1 of \citet{fang2020}; for an edge see
\cref{app:parentsets}. Part (b) follows from the soundness and completeness
of Meek's rules \citep{meek1995}. The empty set is always in
$\mathscr{P}(W)$ (\cref{fig:locvalid}).

\begin{figure}[t]
\centering
\begin{minipage}[b]{0.31\textwidth}\centering
\begin{tikzpicture}[scale=0.85]
  \node[v] (u) at (0,0) {$u$};
  \node[v] (v) at (2.4,0) {$v$};
  \node[v,text=gray] (q) at (1.2,1.8) {$q$};
  \node[v] (s) at (1.2,0.65) {$s$};
  \node[v] (S) at (-0.5,-1.1) {$\sigma_W$};
  \draw[dir,red] (u) -- (v); \draw[dir,del] (u) -- (q);
  \draw[dir,del] (q) -- (v); \draw[dir,del] (q) -- (s);
  \draw[dir,red] (u) -- (s); \draw (s) -- (v);
  \draw[lat] (S) -- (u);
  \path (-0.9,-1.4) rectangle (2.8,2.1);
\end{tikzpicture}
\panel{(a) $\mathcal G_{\{u\}}(\emptyset)$}
\end{minipage}\hfill
\begin{minipage}[b]{0.31\textwidth}\centering
\begin{tikzpicture}[scale=0.85]
  \node[v] (u) at (0,0) {$u$};
  \node[v] (v) at (2.4,0) {$v$};
  \node[v,text=gray] (q) at (1.2,1.8) {$q$};
  \node[v] (s) at (1.2,0.65) {$s$};
  \node[v] (S) at (1.2,-1.1) {$\sigma_W$};
  \draw (u) -- (v); \draw[dir,del] (q) -- (u);
  \draw[dir,del] (q) -- (v); \draw[dir,del] (q) -- (s);
  \draw[dir,red] (u) -- (s); \draw[dir,red] (v) -- (s);
  \draw[lat] (S) -- (u); \draw[lat] (S) -- (v);
  \path (-0.9,-1.4) rectangle (2.8,2.1);
\end{tikzpicture}
\panel{(b) $\GW{\emptyset}$}
\end{minipage}\hfill
\begin{minipage}[b]{0.31\textwidth}\centering
\begin{tikzpicture}[scale=0.85]
  \node[v] (u) at (0,0) {$u$};
  \node[v] (v) at (2.4,0) {$v$};
  \node[v,text=gray] (q) at (1.2,1.8) {$q$};
  \node[v] (s) at (1.2,0.65) {$s$};
  \node[v] (S) at (1.2,-1.1) {$\sigma_W$};
  \draw (u) -- (v); \draw[dir,del] (q) -- (u);
  \draw[dir,del] (q) -- (v); \draw[dir,del] (q) -- (s);
  \draw[dir,red] (s) -- (u); \draw[dir,red] (s) -- (v);
  \draw[lat] (S) -- (u); \draw[lat] (S) -- (v);
  \path (-0.9,-1.4) rectangle (2.8,2.1);
\end{tikzpicture}
\panel{(c) $\GW{\{s\}}$}
\end{minipage}
\caption{Switch MPDAGs $\GW{S}$ for the MPDAG $\mathcal{H}$ of
\cref{fig:locvalid}(a), with $X=\{q\}$. Edges of $\mathcal{H}\langle W,S\rangle$
oriented differently from $\mathcal{H}$ are red; the deleted $q$ and its edges
are grey and dotted. (a)~$W=\{u\}$ and $S=\emptyset$: the parents of $u$ are
fixed to $\pa(u)\cup\emptyset$, so every other edge at $u$ points away from
it; edges away from $u$, such as $s-v$, can stay undirected.
(b),~(c)~$W=\{u,v\}$ with the two sets $\emptyset$ and $\{s\}$ of
$\mathscr{P}(W)$: the shared parents $\pa(W)\cup S$ point into both endpoints, every
other edge at $u$ and $v$ points away, $u-v$ stays undirected, and one
switch points into both endpoints.}
\label{fig:switch}
\end{figure}
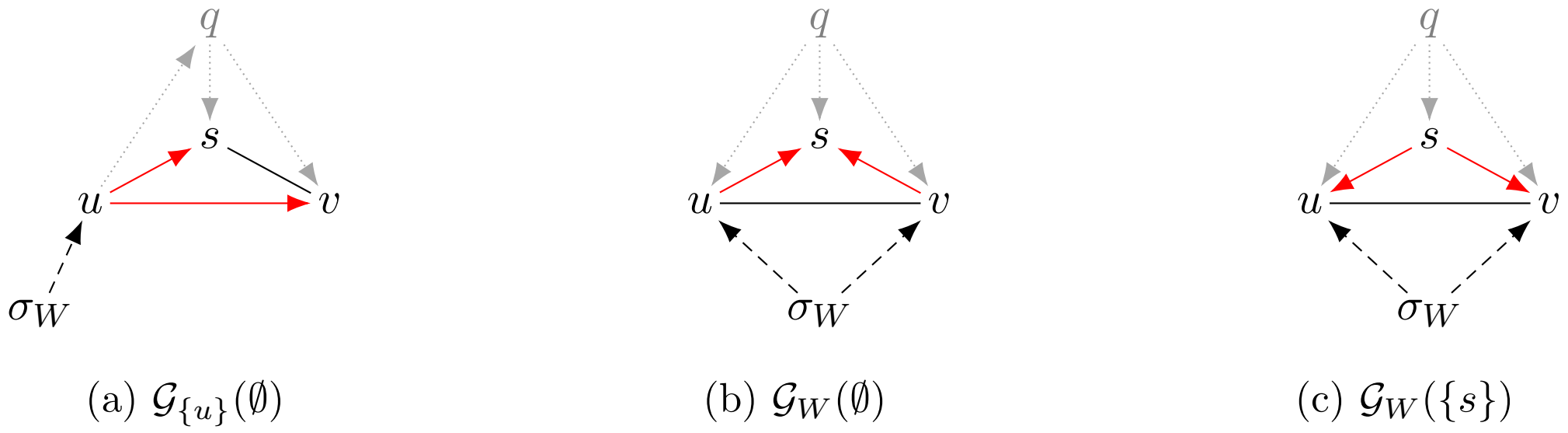

Write $F=W\setminus X$. Relevance and witnesses become d-separations in
the following MPDAGs (\cref{fig:switch}).
\begin{defn}[Switch MPDAG]
\label{def:switchmpdag}
For $S\in\mathscr{P}(W)$ with $F\neq\emptyset$, let
$\GW{S}=\bigl(\mathcal{H}\langle W,S\rangle+\sigma_W\bigr)-X$, where $\sigma_W$ is one
switch with $\sigma_W\to w$ for each $w\in F$, representing a joint change of
their mechanisms.
\end{defn}

\begin{lemma}[Switch MPDAGs]
\label[lemma]{lem:mpdagform}
Let $S\in\mathscr P(W)$ and $F\neq\emptyset$.
\begin{enumerate}[(a)]
  \item $\GW{S}$ is an MPDAG.
  \item Nodes of $X$ are never relevant. If
    $\mathcal{D}\in[\mathcal{H}\langle W,S\rangle]$, then some node of $W$
    is relevant in $\mathcal{D}$ if and only if
    $\sigma_W\nci_{\GW{S}}Y\mid Z$; for an edge, this is (W2) at
    $\mathcal{D}$.
\end{enumerate}
\end{lemma}

Write $\phi_W(S)$ for $\sigma_W\nci_{\GW{S}}Y\mid Z$ (\cref{fig:switch}),
and $\phi_k$ and $\phi_{uv}$ for $\phi_{\{k\}}$ and $\phi_{\{u,v\}}$.
If $F=\emptyset$, no node of $W$ is relevant by \cref{lem:mpdagform}(b), so
we assume $F\neq\emptyset$ from now on.

\subsection{Monotonicity of Relevance and Witnesses}
\label{sec:poly-test}
By \cref{lem:mpdagform,thm:fanghe}, deciding relevance and witnesses
amounts to checking $\phi_W(S)$ for every $S\in\mathscr{P}(W)$.
\Cref{thm:mono} shows how $\phi_W(S)$ depends on $S$.
\begin{proposition}[Monotonicity]
\label[proposition]{thm:mono}
Let $S\subset S'$ be in $\mathscr{P}(W)$.
\begin{enumerate}[(a)]
  \item If $F\cap Z=\emptyset$, then $\phi_W(S')\Rightarrow\phi_W(S)$.
  \item If $F\cap Z\neq\emptyset$, then $\phi_W(S)\Rightarrow\phi_W(S')$.
\end{enumerate}
\end{proposition}

\Cref{thm:mono} holds because enlarging $S$ by one node $d$ reverses the edges from $W$ into $d$, and
adding the edge from the switch to $d$ makes the DAGs before and after
Markov equivalent. That edge changes nothing when $F\cap Z\neq\emptyset$,
and can be bypassed through a node of $F$ otherwise (\cref{app:mono}).

\begin{figure}[t]
\centering
\newcommand{\hasse}[1]{%
\begin{tikzpicture}[xscale=1.1,yscale=1.0]
  \node[v] (e) at (1.2,0) {$\emptyset$};
  \node[v] (a) at (0,1.2) {$\{a\}$};
  \node[v] (b) at (1.2,1.2) {$\{b\}$};
  \node[v] (c) at (2.4,1.2) {$\{c\}$};
  \node[v] (ab) at (0.6,2.4) {$\{a,b\}$};
  \node[v] (bc) at (1.8,2.4) {$\{b,c\}$};
  \draw (e) -- (a); \draw (e) -- (b); \draw (e) -- (c);
  \draw (a) -- (ab); \draw (b) -- (ab); \draw (b) -- (bc); \draw (c) -- (bc);
  #1
  \path (-0.6,-0.4) rectangle (3.0,2.8);
\end{tikzpicture}}
\begin{minipage}[b]{0.45\textwidth}\centering
\hasse{\node[cbox,minimum width=8mm] at (e) {};
  \draw[dir,red] (3.0,2.4) -- (3.0,0);}
\panel{(a) $F\cap Z=\emptyset$: test $\emptyset$}
\end{minipage}\hfill
\begin{minipage}[b]{0.45\textwidth}\centering
\hasse{\node[cbox,minimum width=11mm] at (ab) {};
  \node[cbox,minimum width=11mm] at (bc) {};
  \draw[dir,red] (3.0,0) -- (3.0,2.4);}
\panel{(b) $F\cap Z\neq\emptyset$: test maximal sets}
\end{minipage}
\caption[Possible parent sets ordered by inclusion]{The sets of
$\mathscr{P}(W)$ for $W=\{k\}$, ordered by inclusion, for $\mathcal{H}=$ \igraph{\node(a)at(0,0){$a$}; \node(b)at(1.8,0){$b$}; \node(c)at(3.6,0){$c$};
  \node(k)at(1.8,1.4){$k$};
  \draw(a)--(b); \draw(b)--(c); \draw(k)--(a); \draw(k)--(b); \draw(k)--(c);}:
here $\sib(W)=\{a,b,c\}$, and $\mathscr{P}(W)$ consists of its cliques. By
\cref{thm:mono}, $\phi_W$ propagates along the red arrow, so only the boxed
sets are tested: (a)~$\emptyset$ if $F\cap Z=\emptyset$; (b)~the largest set
in each maximal clique otherwise.}
\label{fig:mono}
\end{figure}

\begin{lemma}[Largest sets inside a clique]
\label[lemma]{lem:unions}
Let $K\subseteq\sib(W)$ be a clique. Starting from $S=K$, repeatedly delete
any $s\in S$ that has some $c\in\adj(W)\setminus(S\cup\pa(W))$ with
$c\to s$, and let $S^*_K$ be the result. Then $S^*_K\in\mathscr{P}(W)$, and
$S^*_K$ contains every subset of $K$ that lies in $\mathscr{P}(W)$.
\end{lemma}

\Cref{fig:mono} illustrates the consequence of \Cref{thm:mono} and \cref{lem:unions} for the test in \Cref{thm:test}.

\subsection{Testing Relevance and Witnesses}
\begin{theorem}[Testing conditions (ii) and (iii) for an MPDAG $\mathcal{H}$]
\label{thm:test}
Let $\mathcal{H}$ be an MPDAG, and let $W=\{k\}$ for a node $k\neq Y$, or $W=\{u,v\}$
for a label-crossing edge $u-v$. If $k\in X$, then $k\notin R$; if
$u,v\in X$, then no DAG of $[\mathcal{H}]$ is a witness at $u-v$. Otherwise:
\begin{itemize}
  \item if $F\cap Z=\emptyset$, then $k\in R$ if and only if
    $\phi_k(\emptyset)$, and some DAG of $[\mathcal{H}]$ is a witness at $u-v$
    if and only if $\phi_{uv}(\emptyset)$;
  \item if $F\cap Z\neq\emptyset$, then $k\in R$ if and only if
    $\phi_k(S^*_K)$, and some DAG of $[\mathcal{H}]$ is a witness at $u-v$ if
    and only if $\phi_{uv}(S^*_K)$, for some maximal clique $K$ of the
    skeleton of $\mathcal{H}$ on $\sib(W)$ ($K=\emptyset$ if $\sib(W)=\emptyset$).
\end{itemize}
\end{theorem}

For (ii) it suffices to test sourceless $k\neq Y$; $Y$ itself is always in
$R$, since the switch into $Y$ is a d-connecting path, so (ii) requires $Y$
not to be sourceless.

\begin{figure}[H]
\centering
\newcommand{\basenodes}{%
  \node[v] (k1) at (0,0) {$k_1$};
  \node[v] (w) at (1.2,0) {$w$};
  \node[v] (w2) at (2.4,0) {$w'$};
  \node[v] (k2) at (3.6,0) {$k_2$};
  \node[v] (t) at (0.6,1.0) {$t$};
  \node[v] (y) at (1.8,-2.3) {$Y$};
  \node[v] (s) at (1.8,-0.95) {$\sigma_W$};}
\newcommand{\xedges}{\path (-0.4,-2.7) rectangle (4.6,1.6);}
\newcommand{\testedges}{%
  \draw[dir] (k1) -- (y); \draw[dir] (k2) -- (y); \draw[dir] (k1) -- (t);
  \draw[dir,red] (w) -- (k1); \draw[dir,red] (w) -- (t);
  \draw (w) -- (w2); \draw[dir,red] (w2) -- (k2);
  \draw[lat] (s) -- (w); \draw[lat] (s) -- (w2);}
\begin{minipage}[b]{0.45\textwidth}\centering
\begin{tikzpicture}
  \basenodes
  \node[cbox] at (w) {};
  \node[cbox] at (w2) {};
  \xedges
  \testedges
\end{tikzpicture}
\panel{(a) $Z=\{w,w'\}$: $\sigma_W\ci Y\mid Z$}
\end{minipage}\hfill
\begin{minipage}[b]{0.45\textwidth}\centering
\begin{tikzpicture}
  \basenodes
  \node[cbox] at (w) {};
  \begin{scope}[on background layer]
    \draw[hl] (s.center) -- (w2.center) -- (k2.center) -- (y.center);
  \end{scope}
  \xedges
  \testedges
\end{tikzpicture}
\panel{(b) $Z=\{w\}$: $\sigma_W\nci Y\mid Z$}
\end{minipage}
\caption{The test of \cref{thm:test} on \cref{ex:pieces}, for
$W=\{w,w'\}$. The nodes $w$ and $w'$ have no common undirected neighbour, so
$\sib(W)=\emptyset$ and the test is one d-separation in the switch MPDAG $\GW{\emptyset}$; in
which $X$ is deleted, red edges are oriented by fixing the parents of $w$
and $w'$, and $w-w'$ stays undirected. (a)~With
$Z=\{w,w'\}$, every path from $\sigma_W$ meets $w$ or $w'$ as a conditioned
non-collider, so there is no witness, and the effect is transportable.
(b)~With $Z=\{w\}$, the path $\sigma_W\to w'\to k_2\to Y$ is d-connecting, so $w-w'$ carries a witness.}
\label{fig:test}
\end{figure}
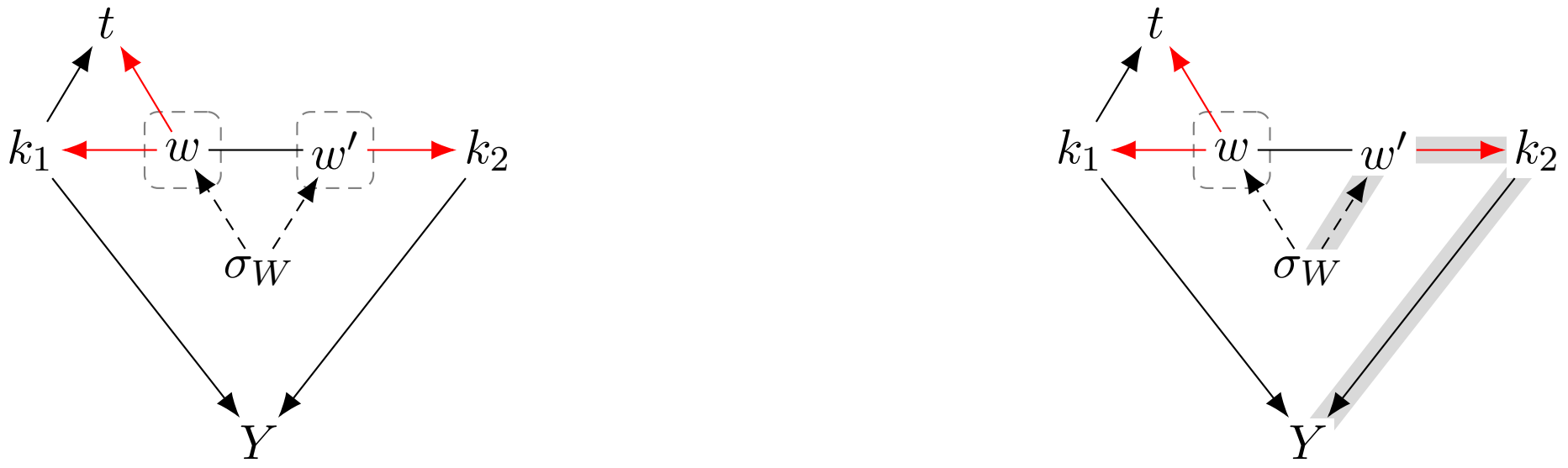

See \cref{fig:test} for an application of the test to \cref{ex:pieces}.

\begin{proposition}[Cost of the test]
\label[proposition]{prop:cost}
\leavevmode
\begin{enumerate}[(a)]
  \item Each test in \cref{thm:test} costs one Meek closure and one MPDAG
    d-separation.
  \item Each $W$ needs at most $|\sib(W)|+1$ tests.
  \item Hence $R$ and the witness condition are decided in time polynomial
    in $|V|$, and, with (i) decided by \citet{laplante2025}, so is
    transportability (\cref{thm:transport}) for every MPDAG $\mathcal{H}$.
\end{enumerate}
\end{proposition}

\section{When the Effect Is Not Transportable}
\label{sec:ida}

When (ii) holds but (i) or (iii) fails, the sources do not determine the
target effect, but they restrict it to the finite set
\[
  \mathscr{V}=\{\,e(\mathcal{D},T_{\mathcal{D}}): \mathcal{D}\in[\mathcal{H}]\,\},
\]
which contains the true effect. Listing such a set parallels IDA
\citep{maathuis2009} and its extension to MPDAGs \citep{fang2020}, which
return the possible values of a non-identifiable effect from the possible
parent sets of the treatment. Our procedure instead splits the class by
orienting edges, and must also handle witnesses.

Let $\mathcal{L}$ be an MPDAG with $[\mathcal{L}]\subseteq[\mathcal{H}]$ and the same discrepancies
$\Delta_i$. If (i), (ii) or (iii) holds for $\mathcal{H}$, it holds for $\mathcal{L}$: the clean
sets are unchanged, and each condition quantifies over the DAGs or the
undirected edges of the class, so it only becomes weaker as the class
shrinks. \Cref{alg:ida} uses this: it splits $[\mathcal{H}]$ by orienting
undirected edges until the effect is transportable in each part. Since $\mathcal{L}$
is an MPDAG, (i) is decided by \citet{laplante2025} and the witness
condition by \cref{thm:test} applied to $\mathcal{L}$.

\begin{algorithm}[H]
\caption{\PE$(\mathcal{L})$}
\label{alg:ida}
\begin{algorithmic}[1]
  \REQUIRE MPDAG $\mathcal{L}$ with $[\mathcal{L}]\subseteq[\mathcal{H}]$; source distributions; clean sets
  \ENSURE a set of target effects
  \IF[transportable, \cref{thm:transport}]{(i) holds in $\mathcal{L}$ and $\mathcal{L}$ has no covered-edge witness}
    \RETURN $\{f(T_{\mathcal{D}})\}$ for any $\mathcal{D}\in[\mathcal{L}]$ \COMMENT{\cref{cor:formula} applied to $\mathcal{L}$}
  \ENDIF
  \STATE pick an undirected edge $u-v$ of $\mathcal{L}$
  \STATE $\mathcal{L}_1\gets$ Meek closure of $\mathcal{L}+\{u\to v\}$;\quad $\mathcal{L}_2\gets$ Meek closure of $\mathcal{L}+\{v\to u\}$
  \RETURN \PE$(\mathcal{L}_1)\,\cup\,$\PE$(\mathcal{L}_2)$
\end{algorithmic}
\end{algorithm}

\begin{theorem}[Possible target effects]
\label{thm:ida}
Under \cref{as:dag}, positivity and (ii), \PE$(\mathcal{H})$ terminates; at each
leaf $\mathcal{L}$, $e(\mathcal{D},T_{\mathcal{D}})$ is the same for every $\mathcal{D}\in[\mathcal{L}]$; and the leaf values
are exactly $\mathscr{V}$, which contains the true target effect. This holds
for every rule for choosing the edge in line~4.
\end{theorem}

The output can be reported as the distinct values in $\mathscr{V}$ or as the
range $[\min\mathscr{V},\max\mathscr{V}]$. Different leaves can give the same
value, so the number of leaves sharing a value is not a probability. Repeats
arise because \cref{alg:ida} branches at $\mathcal{L}$ only when the effect is not
transportable in $\mathcal{L}$, which guarantees that some leaf below $\mathcal{L}_1$ and some
leaf below $\mathcal{L}_2$ differ, not that all do. Each leaf test is polynomial
(\cref{prop:cost}), and
\[
  |\mathscr{V}| \;\le\; \#\text{leaves} \;\le\; |[\mathcal{H}]|.
\]
The sets of DAGs on which the target effect is constant are unions of
leaves but need not be the class of a single MPDAG, so in general no rule
for choosing the edge in line~4 avoids repeats. Branching on an edge that
carries a witness, or else on the first undirected edge of a proper possibly
causal path from $X$, keeps the tree small in practice: in the simulations
of \cref{tab:ida}, this targeted rule gave about half as many leaves as
$[\mathcal{H}]$ has DAGs, close to the lower bound $|\mathscr{V}|$, with repeats at
$2\%$ of leaves, whereas a random rule gave $0.74$ times as many leaves as
DAGs, a third of them repeats.

If one source is clean for every node, there are no witnesses, and the
procedure branches only where (i) fails, like Algorithm~2 (CIDME) of
\citet{laplante2025}, which also returns one expression per leaf; the new
part is branching on edges that carry a witness. If (ii) fails, the target
mechanism of a relevant node is unconstrained, and the possible target
effects form a continuum for generic parameters.

\paragraph{Simulation setting.} Each instance has a true DAG $\mathcal{D}$ on at most
nine binary variables and two or three sources. Background knowledge orients
each undirected edge of the CPDAG of $\mathcal{D}$ as in $\mathcal{D}$ with probability
$0.2$--$0.3$, and $\mathcal{H}$ follows by \cref{def:H} with
$\Delta_{ij}=\Delta_i\cup\Delta_j$. Mechanisms are conditional probability
tables with entries drawn from $[0.1,0.9]$; each source redraws the
mechanisms in its $\Delta_i$, and sourceless nodes are redrawn at every
evaluation. $\mathscr{V}$ is computed by evaluating $e(\mathcal{D}',T_{\mathcal{D}'})$ at all
$(x,z)$ for every $\mathcal{D}'\in[\mathcal{H}]$. The test settings are: \emph{random} DAGs on
$4$--$6$ nodes with random $\Delta_i$, $X$, $Y$ and $Z$; \emph{regional}, a
chordal component whose clean sources are assigned in connected regions,
with heavy conditioning and $Y$ a child of non-adjacent component nodes;
\emph{buckets}, a chordal component in which each node is clean in one
random source; and \emph{common parent}, a chordal component with a parent
shared by all its nodes, as $X$ is in \cref{ex:pieces}. For each setting we
drew instances until 1,000 satisfied (ii), had at most 13 undirected edges
in $\mathcal{H}$, and had a non-transportable effect; the 9,508 transportable
instances met on the way each gave a single leaf, equal to $\mathscr{V}$.
Each instance was run with two rules for choosing the edge in line~4 of
\cref{alg:ida}: \emph{targeted}, an edge carrying a witness if there is one,
and otherwise the first edge of a proper possibly causal path from $X$; and
\emph{random}, a random undirected edge.

\begin{table}[t]
\centering
\small
\begin{tabular}{lrrrr}
  \toprule
  & & & \multicolumn{2}{c}{\#leaves\,/\,\#repeats} \\
  \cmidrule(lr){4-5}
  Test setting & Total \(|[\mathcal{H}]|\) & Total \(|\mathscr{V}|\) & targeted & random \\
  \midrule
  random        &  3,242 &  2,389 &  2,447\,/\,58  &  2,814\,/\,425 \\
  regional      &  7,522 &  2,778 &  2,854\,/\,76  &  4,874\,/\,2,096 \\
  buckets       &  7,820 &  3,902 &  3,986\,/\,84  &  5,931\,/\,2,029 \\
  common parent &  4,836 &  2,588 &  2,594\,/\,6   &  3,680\,/\,1,092 \\
  \midrule
  total         & 23,420 & 11,657 & 11,881\,/\,224 & 17,299\,/\,5,642 \\
  \midrule
  \multicolumn{3}{l}{\#leaves $/$ total \(|[\mathcal{H}]|\)} & 0.51 & 0.74 \\
  \multicolumn{3}{l}{\#repeats $/$ \#leaves}       & 0.02 & 0.33 \\
  \bottomrule
\end{tabular}
\caption{\Cref{alg:ida} on 1,000 simulated MPDAGs per test setting, in each
of which the effect is not transportable. Total $|[\mathcal{H}]|$ is the total number
of DAGs represented by the generated MPDAGs, and total $|\mathscr{V}|$ the
total number of distinct effect values over these DAGs. For two rules for
choosing the edge in line~4 of \cref{alg:ida} (\emph{targeted}: an edge
carrying a witness if there is one, and otherwise the first edge of a
proper possibly causal path from $X$; \emph{random}: a random undirected
edge), the table gives the number of leaves and the number of repeats,
leaves whose value another leaf also gives (\#leaves minus total
$|\mathscr{V}|$). In every instance the leaves partitioned $[\mathcal{H}]$, each leaf
had a constant value, and the leaf values equalled $\mathscr{V}$.}
\label{tab:ida}
\end{table}
\section{Discussion and Conclusion}
\label{sec:discussion}

We studied when a conditional causal effect in a target domain without data
is determined by several source domains whose mechanisms differ from the
target's at known nodes, when the shared causal DAG is known only up to an
equivalence class. Pairs of sources identify exactly the MPDAG $\mathcal{H}$ of
\cref{def:H}, which \cref{alg:orient} recovers with fewer invariance tests
than separate searches for each separated edge. \Cref{thm:transport} reduces transportability to three conditions:
identifiability in $\mathcal{H}$, a clean source for every possibly relevant node, and
no covered-edge witness. The last condition has no counterpart when the
graph is known: it fails when two adjacent nodes need different clean
sources and the orientation of their edge, which the sources cannot determine,
matters for the effect. \Cref{thm:test} decides the conditions by
d-separations in polynomially many switch MPDAGs, and when every relevant
node has a clean source but the effect is not transportable,
\cref{alg:ida} returns exactly the set of target effects consistent with
the sources.

Our results suggest extensions along the following lines.
\begin{itemize}
  \item \emph{Latent confounding.} We assume causal sufficiency.
    \citet{li2024} learn equivalence classes of selection diagrams with
    latent variables and leave transportability over them open; extending the notions of 
    relevance, clean sources and covered-edge witnesses to PAGs needs a replacement for
    the covered-edge reversals of \citet{chickering1995} on which \cref{thm:transport} depends.
  \item \emph{Unknown discrepancies.} The target has no data, so the discrepancy
    $\Delta_i$ must come from knowledge of how the domains arose. If they
    are uncertain, the conditions can be checked for each plausible choice,
    and the pairwise sets $\Delta_{ij}$ could be learned from the sources as
    in multi-domain discovery \citep{huang2020,li2023}.
  \item \emph{Sourceless relevant nodes.} If (ii) fails, the target effects
    consistent with the sources form a continuum; bounds in the spirit of
    \citet{jalaldoust2024}, taken over $[\mathcal{H}]$, would extend
    \cref{alg:ida}.
  \item \emph{Finite samples.} The orientation step relies on invariance
    tests and pairwise faithfulness (\cref{as:faith}), and \cref{alg:orient}
    may need a number of tests exponential in the largest clique size
    (\cref{rem:reductions}); score-based alternatives that fit pairs of
    sources jointly, as GIES does for interventional data \citep{hauser2012},
    are not analysed here. Estimating the transport formula, which combines
    conditionals from different sources, also raises questions of
    efficiency.
\end{itemize}

\acks{We thank Alexis Bellot for discussions regarding domain generalisation under Markov equivalence, Emilija Perkovic for the positive feedback, and Kayvan Sadeghi and Terry Soo for their support. We also thank Claude for the simulations, literature review and restructuring of the writing.
}

\appendix

\section{Proofs for \texorpdfstring{\cref{sec:orient}}{Section 3}}
\label{app:orient}

\begin{proof}[Proof of \cref{thm:orient}]
Write $\zeta=\zeta_{ij}$; in $\mathcal{D}^{ij}$ it is a root with $\zeta\to k$, not
adjacent to $\ell$.

\emph{(a)} We first show that the rule orients every separated edge $k-\ell$
as in $\mathcal{D}$. If $\ell\to k$, then $\pa_{\mathcal{D}}(\ell)=\pa_{\GI}(\ell)\cup T^*$ with
$T^*\subseteq\sib_{\GI}(\ell)\setminus\{k\}$, since $\mathcal{D}$ keeps the directed
edges of $\GI$ and $k$ is a child of $\ell$. So $\pa_{\mathcal{D}}(\ell)$ is searched,
and the local Markov property gives $X_\ell\ci\zeta\mid X_{\pa_{\mathcal{D}}(\ell)}$
(\cref{fig:orient}(b)). If $k\to\ell$, no searched set contains $k$, so
$\zeta\to k\to\ell$ is open given each of them (\cref{fig:orient}(c)), and by \cref{as:faith} no invariance holds. The rule thus
orients every separated edge as in $\mathcal{D}$, and Meek's rules, which are sound,
give $\mathcal{H}$.

\emph{(b) Only if.} Next, we show that no DAG outside $[\mathcal{H}]$ fits. Let $\mathcal{D}'\in[\GI]\setminus[\mathcal{H}]$. Every orientation of $\mathcal{H}$
follows by sound rules from those of separated edges, so $\mathcal{D}'$ reverses a
separated edge $k-\ell$, say with $k\in\Delta_{ij}$. Exactly one of $\mathcal{D}^{ij}$
and $\mathcal{D}'^{ij}$ has the v-structure $\zeta\to k\leftarrow\ell$, so they are
not Markov equivalent \citep{verma1990}, and the pooled distribution cannot
be faithful to both.

\emph{If.} Finally, we show that every DAG of $[\mathcal{H}]$ fits.
Let $\mathcal{D}'\in[\mathcal{H}]$. A v-structure $\zeta\to m\leftarrow a$ requires
$m\in\Delta_{ij}$ and $a\notin\Delta_{ij}$, so $a-m$ is separated and
oriented alike in $\mathcal{D}$ and $\mathcal{D}'$; hence $\mathcal{D}^{ij}$ and $\mathcal{D}'^{ij}$ are Markov
equivalent. The mechanisms $\pi^i(x_m\mid x_{\pa_{\mathcal{D}'}(m)})$ reproduce each
$\pi^i$, which is Markov to $\mathcal{D}'$; they respect sharing, since for
$m\notin\Delta_{ij}$ the local Markov property of $\mathcal{D}'^{ij}$ gives
$X_m\ci\zeta\mid X_{\pa_{\mathcal{D}'}(m)}$; and \cref{as:faith} carries over to the
Markov-equivalent $\mathcal{D}'^{ij}$.
\end{proof}

\begin{proof}[Proof of \cref{lem:parents}]
$\mathcal{D}$ keeps the directed edges of $\GI$, so
$\pa_{\GI}(\ell)\subseteq\pa_{\mathcal{D}}(\ell)\subseteq\pa_{\GI}(\ell)\cup\sib_{\GI}(\ell)$.
Two non-adjacent parents $a,b\in\sib_{\GI}(\ell)$ would form a v-structure
$a\to\ell\leftarrow b$ shared by every DAG of $[\GI]$, contradicting that
$a-\ell$ is undirected in $\GI$.
\end{proof}

\begin{proof}[Proof of \cref{prop:alg}]
We first show that every orientation made is correct. By induction, $\mathcal{G}$ is an MPDAG with $\mathcal{D}\in[\mathcal{G}]$, so the proof of
\cref{thm:orient}(a) applies to $\mathcal{G}$ with cliques in place of all subsets: if
$\ell\to k$, then $\pa_{\mathcal{D}}(\ell)=\pa_{\mathcal{G}}(\ell)\cup T^*$ for a clique $T^*$ of
$\sib_{\mathcal{G}}(\ell)\setminus\{k\}$ (\cref{lem:parents}), which is searched; if
$k\to\ell$, no searched set contains $k$. If $\ell$ is invariant given
$C^\star$ and $k'\in\sib_{\mathcal{G}}(\ell)\cap\Delta_{ij}$ lies outside $C^\star$,
then $C^\star$ is also searched for the separated edge $k'-\ell$, so
$\ell\to k'$ in $\mathcal{D}$. Finally, we show that the loop returns $\mathcal{H}$.
Each round directs at least one edge, and the loop
ends when every separated edge is directed; since Meek's rules are sound,
$\mathcal{G}$ is then $\mathcal{H}$.
\end{proof}

The next lemma is used in \cref{app:transport}.

\begin{lemma}[Reproducing the sources]
\label[lemma]{lem:reproduce}
Let $\mathcal{H}$ be as in \cref{sec:transport}, let $\mathcal{D}'\in[\mathcal{H}]$, and let
$\pi'^i_m:=\pi^i(x_m\mid x_{\pa_{\mathcal{D}'}(m)})$ for every source $i$ and node
$m$. For every value of the parameters, these mechanisms reproduce each
source's observational distribution and its interventional distributions
$\pi^i(\cdot\mid\doop(X))$, $X\in\mathscr{X}$, and respect sharing between
sources; in particular, all clean sources of a node give it the same
mechanism on $\mathcal{D}'$.
\end{lemma}

\begin{proof}
We first show the observational part and sharing. Each $\pi^i$ is Markov
to $\mathcal{D}$, hence to $\mathcal{D}'$. Fix sources $i\neq j$; their pooled distribution is Markov to
$\mathcal{D}^{ij}$. A v-structure $\zeta_{ij}\to m\leftarrow a$ requires
$m\in\Delta_{ij}$ and $a\notin\Delta_{ij}$, so $a-m$ is separated and
oriented alike in $\mathcal{D}$ and $\mathcal{D}'$; hence $\mathcal{D}^{ij}$ and $\mathcal{D}'^{ij}$ are Markov
equivalent. For $m\notin\Delta_{ij}$, $\zeta_{ij}$ is neither a parent nor a
descendant of $m$ in $\mathcal{D}'^{ij}$, so $\pi'^i_m=\pi'^j_m$. Two clean sources
$i,j$ of $m$ have $m\notin\Delta_i\cup\Delta_j\supseteq\Delta_{ij}$, which
gives the last claim.

Next, we show the interventional part. Let
$X\in\mathscr{X}$. $\GI$ directs every edge with exactly one endpoint in
$X$ (\cref{sec:setting}), so the covered reversals turning $\mathcal{D}$ into $\mathcal{D}'$
\citep{chickering1995} each have both endpoints in $X$ or both outside it. In
the truncated factorisation, a reversal outside $X$ with shared parents $P$
replaces two factors by two with the same product $\pi^i(x_a,x_b\mid x_P)$,
and a reversal inside $X$ changes no kept factor. So $\mathcal{D}$ and $\mathcal{D}'$ give the
same $\pi^i(\cdot\mid\doop(X))$.
\end{proof}

\section{Proofs for \texorpdfstring{\cref{sec:transport}}{Section 4}}
\label{app:transport}

\Cref{thm:transport} follows from \cref{prop:sufficiency} (sufficiency) and
\cref{lem:witness,prop:nec-ii,prop:nec-i} (necessity).

\subsection{Sufficiency}
\label{sec:sufficiency}

We use two facts. \textbf{Fact A}: if two distributions on $\mathcal{D}'$ differ only
in the mechanisms of nodes irrelevant in $\mathcal{D}'$, then $e(\mathcal{D}',\cdot)$ is the
same for both, by rule~1 of the do-calculus for a joint switch, whose
d-separation follows from the separate ones. \textbf{Fact B}: under (i),
$e(\mathcal{D}_1,p)=e(\mathcal{D}_2,p)$ for all $\mathcal{D}_1,\mathcal{D}_2\in[\mathcal{H}]$ and every positive $p$
Markov to the DAGs of $[\mathcal{H}]$.

\begin{proposition}
\label[proposition]{prop:sufficiency}
Under (i), (ii) and (iii), $e(\mathcal{D}',T_{\mathcal{D}'})$ is the same for every
$\mathcal{D}'\in[\mathcal{H}]$ and every choice of mechanisms at sourceless nodes. Hence the effect is
transportable.
\end{proposition}

\begin{proof}
We first note that, by (ii) and Fact A, the mechanisms of sourceless nodes
do not affect $e(\mathcal{D}',\cdot)$ for any $\mathcal{D}'\in[\mathcal{H}]$, so we may choose them
freely.

Next, we reduce to one covered reversal. Any two DAGs
of $[\mathcal{H}]$ are joined by reversals of covered edges on which they differ
\citep{chickering1995}; these edges are undirected in $\mathcal{H}$, so every
intermediate DAG lies in $[\mathcal{H}]$. It therefore suffices to compare $\mathcal{D}_1$ with
$\mathcal{D}_2=\mathcal{D}_1^{\rev}$ for a covered edge $u\to v$ of $\mathcal{D}_1$
(\cref{fig:mixing}(b),~(c)). Let
$P=\pa_{\mathcal{D}_1}(u)$. Since the edge is covered, $u$ and $v$ have the parents
$P$ and $P\cup\{u\}$ in $\mathcal{D}_1$, and $P\cup\{v\}$ and $P$ in $\mathcal{D}_2$, while
every other node has the same parents in both. So every other node has the
same mechanism in $T_{\mathcal{D}_1}$ and $T_{\mathcal{D}_2}$, and the two differ only in the
factor of the pair,
\[
  T_{\mathcal{D}_1}(u,v\mid P)=T_{\mathcal{D}_1}(u\mid P)\,T_{\mathcal{D}_1}(v\mid u,P),
  \qquad
  T_{\mathcal{D}_2}(u,v\mid P)=T_{\mathcal{D}_2}(v\mid P)\,T_{\mathcal{D}_2}(u\mid v,P),
\]
where each conditional is taken from a clean source of its node.

Finally, we show that the reversal keeps the effect, in three cases.
\begin{itemize}
  \item \emph{Common clean source.} If a source $i$ is clean for $u$ and $v$, both factors equal
    $\pi^i(u,v\mid P)$, so $T_{\mathcal{D}_1}=T_{\mathcal{D}_2}$, and Fact B gives equal effects.
  \item \emph{Sourceless endpoint.} If $u$ or $v$ is sourceless, take its mechanism from a clean source
    of the other node, or from any one source if both are sourceless; this
    is the previous case.
  \item \emph{Label-crossing edge.} Otherwise $u-v$ is label-crossing, so by (iii) neither endpoint is
    relevant in $\mathcal{D}_1$ or $\mathcal{D}_2$. On $\mathcal{D}_2$, $T_{\mathcal{D}_1}$ and $T_{\mathcal{D}_2}$ differ only
    at $u$ and $v$, so
    $e(\mathcal{D}_1,T_{\mathcal{D}_1})\overset{\mathrm{B}}{=}e(\mathcal{D}_2,T_{\mathcal{D}_1})
    \overset{\mathrm{A}}{=}e(\mathcal{D}_2,T_{\mathcal{D}_2})$.
\end{itemize}
\end{proof}

\begin{proof}[Proof of \cref{cor:formula}]
Every node that is not sourceless has the target mechanism of any clean
source, so for the true DAG $\mathcal{D}$, $\pi^0$ is $T_{\mathcal{D}}$ with the target's
mechanisms at sourceless nodes. By \cref{prop:sufficiency},
$\pi^0(y\mid\doop(x),z)=e(\mathcal{D}',T_{\mathcal{D}'})$ for every $\mathcal{D}'\in[\mathcal{H}]$, and this is
$f(T_{\mathcal{D}'})$ under (i) \citep{laplante2025}.
\end{proof}

\subsection{Necessity}
\label{sec:necessity}

All counterexamples use discrete models. One pair of models is enough to
show that an effect is not transportable, and with finitely many states
each model is a finite set of probability tables. So generic parameters
avoid a measure-zero set: they satisfy \cref{as:faith} \citep{meek1995strong},
and they make an effect a non-constant function of a relevant mechanism.
Necessity therefore holds even if \cref{def:model} is restricted to models
satisfying \cref{as:faith}, but not necessarily for classes without discrete
models, such as linear Gaussian ones.

\begin{lemma}[Covered-edge witness]
\label[lemma]{lem:witness}
Assume (i), and that a covered-edge witness exists. Then the effect is not
transportable.
\end{lemma}

\begin{proof}
Let $\mathcal{D}$ be a witness with $u\to v$ covered, $\mathcal{D}'=\mathcal{D}^{\rev}$
(as in \cref{fig:mixing}(b),~(c)), $P=\pa_{\mathcal{D}}(u)$,
$a\in\clean(u)$ and $b\in\clean(v)$, so that $u\in\Delta_b$ and
$v\in\Delta_a$. Swapping $\mathcal{D}$ and $\mathcal{D}'$ if needed, $u$ or $v$ is relevant in
$\mathcal{D}'$.

We first build models on $\mathcal{D}$ and $\mathcal{D}'$ that give the same
sources. On $\mathcal{D}$, take a positive target $t$ with mechanisms
$t_u(u\mid P)$ and $t_v(v\mid u,P)$; the sources sharing $u$'s mechanism
with $b$ use $s_u$ for it, those sharing $v$'s mechanism with $a$ use $s_v$,
and all other mechanisms are $t$'s. The target effect is $e(\mathcal{D},t)=e(\mathcal{D}',t)$ by
Fact B. By \cref{lem:reproduce}, $\mathcal{D}'$ reproduces the same sources respecting
sharing, and its candidate target $q$ equals $t$ except at
\begin{align*}
  q(v\mid P)&=\pi^b(v\mid P)=\textstyle\sum_u s_u(u\mid P)\,t_v(v\mid u,P),\\
  q(u\mid v,P)&=\pi^a(u\mid v,P)\propto t_u(u\mid P)\,s_v(v\mid u,P).
\end{align*}

Next, we show that the sources can make $q$ any small change of $t$ at
$u$ or $v$. With
$s_v=t_v$, $q(u\mid v,P)$ is
$t(u\mid v,P)$, and $q(v\mid P)$ ranges over mixtures of the columns of the
generically invertible matrix $[t_v(v\mid u,P)]$, a neighbourhood of
$t(v\mid P)$. With $s_u=t_u$, $q(v\mid P)$ is $t(v\mid P)$, and for $r$ near
$t(u\mid v,P)$, solving $\sum_v r(u\mid v,P)\,g(v)=t_u(u\mid P)$ for $g$
near $t(v\mid P)$ and putting $s_v=rg/t_u$ gives a valid conditional with
$q(u\mid v,P)=r$. So $q$ can be $t$ with the mechanism of $u$ or $v$ in $\mathcal{D}'$
perturbed in any direction.

Finally, we show that some such change alters the effect. For generic $t$, $e(\mathcal{D}',\cdot)$ is a non-constant
rational function of the mechanism of a node relevant in $\mathcal{D}'$
\citep{meek1995strong}, so some choice gives $e(\mathcal{D}',q)\neq e(\mathcal{D},t)$. Perturbing
every other mechanism in some $\Delta_i$ generically, once per group of
sources that share it, keeps the inequality by continuity.
\end{proof}

\begin{proposition}[Necessity of (ii)]
\label[proposition]{prop:nec-ii}
If some $k\in R$ is sourceless, the effect is not transportable.
\end{proposition}

\begin{proof}
Take $\mathcal{D}'\in[\mathcal{H}]$ in which $k$ is relevant and any model on $\mathcal{D}'$. No source
constrains the target mechanism of $k$, so it can vary with the sources
held constant, and since $S_k$ is d-connected to $Y$, the effect changes for generic
parameters \citep{meek1995strong}.
\end{proof}

\begin{proposition}[Necessity of (i)]
\label[proposition]{prop:nec-i}
If the effect is not identifiable in $\mathcal{H}$, it is not transportable.
\end{proposition}

\begin{proof}
There are $\mathcal{D},\mathcal{D}'\in[\mathcal{H}]$ and a positive $t$ Markov to the DAGs of $[\mathcal{H}]$ with
$e(\mathcal{D},t)\neq e(\mathcal{D}',t)$; by continuity this holds on an open set, so $t$ can be
taken generic. On $\mathcal{D}$, let the target be $t$ and the sources be $t$ with
each mechanism in some $\Delta_i$ perturbed by a small generic
$\varepsilon$, once per group of sources that share it. $\mathcal{D}'$ reproduces
these sources respecting sharing (\cref{lem:reproduce}); give it the
candidate target $T_{\mathcal{D}'}$, with $t$'s conditionals at sourceless nodes. As
$\varepsilon\to0$, $T_{\mathcal{D}'}\to t$, so its effect tends to
$e(\mathcal{D}',t)\neq e(\mathcal{D},t)$.
\end{proof}

By \cref{lem:reproduce}, the same arguments hold with interventional source
data.


\section{Proofs for \texorpdfstring{\cref{sec:poly}}{the Test}}
\label{app:test}

Throughout, $\mathcal{H}$ is an MPDAG and $\pa$, $\sib$ and $\adj$ refer to $\mathcal{H}$. We
use that Meek's rules are sound and complete for consistent background
knowledge \citep{meek1995}: if some DAG of $[\mathcal{H}]$ contains a set $O$ of
orientations, the closure of $\mathcal{H}+O$ is an MPDAG with class
$\{\mathcal{D}\in[\mathcal{H}]:O\subseteq \mathcal{D}\}$. We also use \emph{closedness}: no instance of
R1--R4 whose premises hold in $\mathcal{H}$ has an undirected conclusion in $\mathcal{H}$; we
write, for example, ``R2 would orient $u\to v$''.

\subsection{d-Separation in Switch MPDAGs}
\label{app:dsep}

\begin{proof}[Proof of \cref{lem:mpdagform}]
\emph{(a)} We show that $\GW{S}$ is an MPDAG representing the graphs
$(\mathcal{D}+\sigma_W)-X$ for $\mathcal{D}\in[\mathcal{H}\langle W,S\rangle]$
(\cref{fig:switch}(b),~(c)). Let
$\mathcal{G}_0=\mathcal{H}\langle W,S\rangle-X$ and $\mathcal{D}_0=(\mathcal{D}+\sigma_W)-X$. A
rule instance in an induced subgraph is one in the larger graph, and the
v-structures of $\mathcal{D}-X$ are those of $\mathcal{D}$ on $V\setminus X$, so $\mathcal{G}_0$ is closed
under Meek's rules and its v-structures are directed. In $\mathcal{G}_0$ every edge at
a node of $F$ is directed, except the edge inside $W$ when $F=W$, into both
of whose endpoints $\sigma_W$ points. So adding $\sigma_W$ creates no instance of R1
($\sigma_W\to w-c$, $c$ not adjacent to $\sigma_W$), no other rule applies
at $\sigma_W$, which has no undirected edges, and the new v-structures
$\sigma_W\to w\leftarrow p$ are directed. So
$\GW{S}=\mathcal{G}_0+\sigma_W$ has the skeleton and the v-structures of $\mathcal{D}_0$, its
other directed edges are oriented as in $\mathcal{D}_0$, and it is closed under Meek's
rules. By the completeness of the rules with these directed edges as
background knowledge \citep{meek1995}, it is an MPDAG with $\mathcal{D}_0$ in its
class. Hence
$\ci_{\GW{S}}$ is d-separation in $\mathcal{D}_0$ \citep[Lemma~C.1]{henckel2022}.

\emph{(b) Deleting $X$.} We first show that relevance given $X\cup Z$ in
$\mathcal{D}_{\overline X}+\sigma$ becomes d-connection given $Z$ once $X$
is deleted (\cref{fig:switch}, where $X=\{q\}$). Let $\sigma$ be a switch
with children outside $X$. In
$\mathcal{D}_{\overline X}+\sigma$ every node of $X$ has only outgoing edges and is
conditioned on, so it blocks every path through it, and no directed path
enters $X$. Hence $\sigma\ci Y\mid X\cup Z$ in $\mathcal{D}_{\overline X}+\sigma$ if
and only if $\sigma\ci Y\mid Z$ in $(\mathcal{D}+\sigma)-X$. A switch into $x\in X$ is
blocked at $x$, so nodes of $X$ are never relevant.

\emph{Equivalence.} Next, we show that DAGs giving the nodes of $F$ the same
parents outside $F\cup X$ stay Markov equivalent when $\sigma_W$ is added.
Let $\mathcal{D}_1,\mathcal{D}_2$ be Markov equivalent, and let each
$w\in F$ have the same parents outside $F\cup X$ in $\mathcal{D}_1$ and $\mathcal{D}_2$. Then
$(\mathcal{D}_1+\sigma_W)-X$ and $(\mathcal{D}_2+\sigma_W)-X$ are Markov equivalent: they share
a skeleton, their v-structures inside $V\setminus X$ agree, and those at
$\sigma_W$ are $\sigma_W\to w\leftarrow p$ with $w\in F$ and
$p\in\pa(w)\setminus(F\cup X)$, the same in both.

\emph{The statement.} Finally, we show that all DAGs of
$[\mathcal{H}\langle W,S\rangle]$ (\cref{fig:locvalid}(c),~(d)) agree on
whether a node of $W$ is relevant, and that this is read off $\GW{S}$. A
path from $\sigma_W$ starts with $\sigma_W\to w$,
$w\in F$, and continues as a path from $w$; so, by deleting $X$,
$\sigma_W\nci Y\mid Z$ in $(\mathcal{D}+\sigma_W)-X$ if and only if some node of $W$ is
relevant in $\mathcal{D}$. In every DAG of $[\mathcal{H}\langle W,S\rangle]$, each $w\in F$ has
the parents $(\pa(W)\cup S)\setminus X$ outside $F\cup X$
(\cref{thm:fanghe}(b)). These DAGs are Markov equivalent, so by the equivalence the
statement is the same in all of them, and by (a) it is
$\sigma_W\nci_{\GW{S}}Y\mid Z$. For an edge they include both $\mathcal{D}$
and $\mathcal{D}^{\rev}$, so the statement is (W2) (\cref{fig:mixing}(b),~(c)).
\end{proof}
\subsection{Possible Parent Sets of an Edge}
\label{app:parentsets}

We first show some facts of MPDAGs, used throughout this
section and \cref{app:mono}.

\begin{lemma}[Local facts of MPDAGs]
\label[lemma]{lem:local}
Let $a$ be a node of $\mathcal{H}$.
\begin{enumerate}[(a)]
  \item If $b\in\sib(a)$, then $\pa(a)\subseteq\pa(b)\cup\sib(b)$.
  \item If $b\in\sib(a)$, then $\pa(a)\cap\sib(b)$ is a clique.
  \item If $q\in\pa(a)$ and $e\in\pa(q)\setminus\pa(a)$, then $e$ is
    adjacent neither to $a$ nor to any node of $\sib(a)$.
\end{enumerate}
\end{lemma}

\begin{proof}
\emph{(a)} Let $c\to a$. If $c$ were not adjacent to $b$, R1 would orient
$a\to b$; if $b\to c$, R2 would orient $b\to a$.
\emph{(b)} Non-adjacent $c_1,c_2$ in the set would let R3
($b-c_1\to a$, $b-c_2\to a$) orient $b\to a$.
\emph{(c)} If $e$ were adjacent to $a$: $a\to e$ closes the cycle
$a\to e\to q\to a$, and $e-a$ lets R2 orient $e\to a$; so $e\to a$, which is
excluded. Let $b\in\sib(a)$. By (a), $q$ is adjacent to $b$ and $b\to q$ is
not in $\mathcal{H}$. If $e\to b$, R1 would orient $b\to a$. If $b\to e$, then
$b\to e\to q$ forces $b\to q$ (a cycle or R2 otherwise), contradicting (a).
If $e-b$, R4 ($b-e$, $e\to q$, $q\to a$) would orient $b\to a$.
\end{proof}

Next, we show an analogue of \citet[Theorem~1]{fang2020} for $m$ pairwise adjacent nodes at once.

\begin{lemma}[Joint parent sets]
\label[lemma]{lem:joint}
Let $w_1,\dots,w_m$ be pairwise joined by undirected edges of $\mathcal{H}$, and let
$A$ be disjoint from $\{w_1,\dots,w_m\}$. Put
$A_i=A\cup\{w_1,\dots,w_{i-1}\}$. Some $\mathcal{D}\in[\mathcal{H}]$ has $\pa_{\mathcal{D}}(w_i)=A_i$ for all
$i$ if and only if, for every $i$,
\begin{enumerate}
  \item[(L1)] $\pa(w_i)\subseteq A_i$; and
  \item[(L2)] $N_i:=A_i\setminus\pa(w_i)$ lies in $\mathscr{P}(w_i)$.
\end{enumerate}
\end{lemma}

\begin{proof}
Necessity is \cref{thm:fanghe}(a) for $W=\{w_i\}$, that is,
\citet[Theorem~1]{fang2020}, at each $w_i$.

For sufficiency, we first orient the $w_i$ one at a time, last first: put
$\mathcal{H}_{m+1}=\mathcal{H}$ and $\mathcal{H}_i=\mathcal{H}_{i+1}\langle w_i,N_i\rangle$ for $i=m,\dots,1$. It
suffices that (L1) and (L2) hold for $w_i$ in $\mathcal{H}_{i+1}$: then
\citet[Theorem~1]{fang2020} in $\mathcal{H}_{i+1}$ gives a non-empty class in which
$\pa(w_i)=A_i$, and $\pa(w_j)=A_j$ for $j>i$ is kept, since all edges at
$w_j$ are directed. Any $\mathcal{D}\in[\mathcal{H}_1]$ then works.

Next, we show that orienting $w_j$ does not break (L1) and (L2) for
$w_i$, $i<j$. In passing from $\mathcal{H}_{j+1}$ to $\mathcal{H}_j$ every new arrowhead lies on
$w_j$ or on a descendant of $w_j$. The orientations fixing $\pa(w_j)$ point
into $w_j$ or into children of $w_j$. If a Meek rule orients $a\to b$, one of its
directed premises is new, since otherwise it applies in $\mathcal{H}_{j+1}$, which is
closed; in each rule the head of every directed premise reaches $b$ along
the premises and the conclusion, so $b$ is a descendant of $w_j$ by
induction. Now fix $i<j$. The nodes of $A_i\cup\{w_i\}\subseteq A_j$ are
parents of $w_j$, so they are not descendants of $w_j$ in the acyclic
$\mathcal{H}_j$, and none of them gains an arrowhead. Hence in $\mathcal{H}_{i+1}$,
$\pa(w_i)\subseteq A_i$, the edges between $w_i$ and $N_i$ are still
undirected, $N_i$ is still a clique, and every edge $c\to t$ with $t\in N_i$
is already in $\mathcal{H}$, where $N_i\in\mathscr{P}(w_i)$ rules it out.
\end{proof}

\Cref{thm:fanghe}(a) for $W=\{u,v\}$ is now \cref{lem:joint} applied to $(u,v)$
(\cref{fig:locvalid} shows two examples).

\begin{proof}[Proof of \cref{thm:fanghe}(a) for $W=\{u,v\}$]
Reversing a covered edge stays in $[\mathcal{H}]$ and keeps the parents outside $W$
\citep{chickering1995}, so we may take $u\to v$. Let $P=\pa(W)\cup S$,
$Q=\pa(v)\setminus\pa(u)$ and $J=(\pa(u)\setminus\pa(v))\cup\{u\}$. We
first collect three facts, all from \cref{lem:local}:
\begin{enumerate}
  \item[(F1)] every node of $\pa(u)$ is adjacent to every node of $\sib(u)$,
    and likewise for $v$ (part (a));
  \item[(F2)] $Q\subseteq\sib(u)$ and $J\subseteq\sib(v)$ are cliques
    (parts (a), (b) for the edge $u-v$);
  \item[(F3)] no $c\notin P\cup W$ adjacent to $u$ points into $Q$, and no
    $c\notin P\cup W$ adjacent to $v$ points into $J$ (part (c); for $u\in J$,
    $c\to u$ gives $c\in\pa(u)\subseteq P$).
\end{enumerate}
Next, we apply \cref{lem:joint} with $(w_1,w_2)=(u,v)$ and $A=P$: some $\mathcal{D}\in[\mathcal{H}]$ with
$u\to v$ has $\pa_{\mathcal{D}}(w)\setminus W=P$ for $w\in W$ if and only if (L1) and
(L2) hold at $u$ and $v$. (L1)
holds at both, since $\pa(u)\subseteq P$ and $\pa(v)\subseteq P\cup\{u\}$.
For (L2), $N_1=Q\cup S\subseteq\sib(u)$ and $N_2=J\cup S\subseteq\sib(v)$.
By (F1) and (F2) these are cliques if and only if $S$ is. By (F3), they lie
in $\mathscr{P}(u)$ and $\mathscr{P}(v)$ if and only if no
$c\in\adj(W)\setminus P$ points into $S$. This is the condition of
\cref{thm:fanghe}(a) for $W$.
\end{proof}

\subsection{Monotonicity}
\label{app:mono}

First, we show that $S$ can be enlarged to $S'$ one node at a time within
$\mathscr{P}(W)$.

\begin{lemma}[Accessibility]
\label[lemma]{lem:access}
Let $S\subset S'$ be in $\mathscr{P}(W)$. There are sets
$S=S_1\subset\dots\subset S_r=S'$ in $\mathscr{P}(W)$, each adding one node
$d$, and for each step a DAG $\mathcal{D}\in[\mathcal{H}\langle W,S_i\rangle]$, with $u\to v$ if
$W=\{u,v\}$, in which $d$ has the parents $P\cup W$, where
$P=\pa(W)\cup S_i$. Reversing the edges from $W$ into $d$, the last node of
$W$ first, gives a DAG $\mathcal{D}'\in[\mathcal{H}\langle W,S_{i+1}\rangle]$.
\end{lemma}

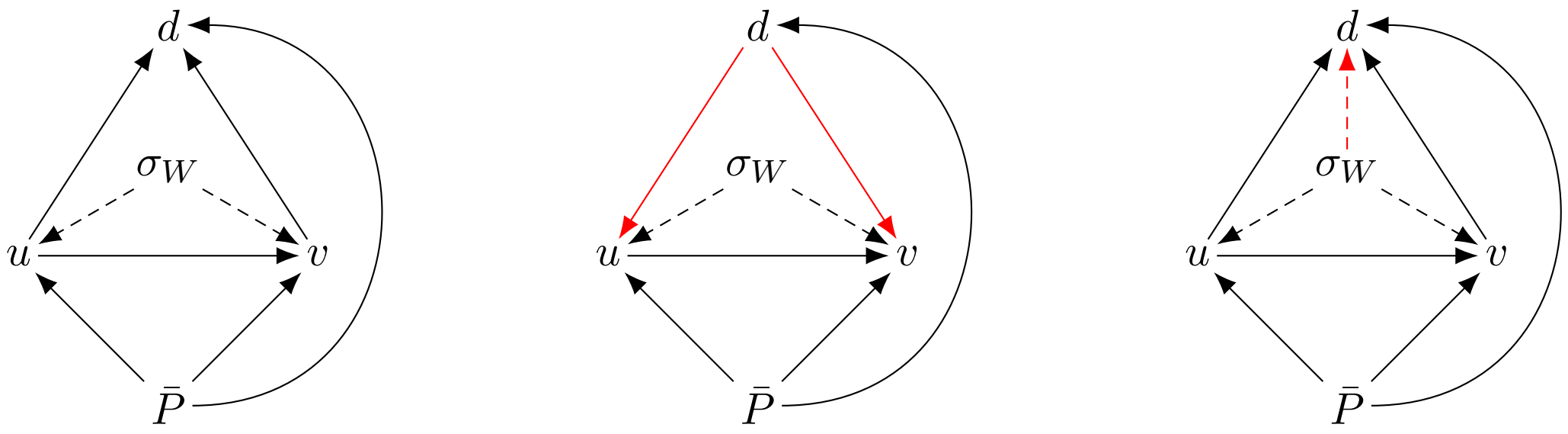
\begin{figure}[H]
\centering
\begin{minipage}[b]{0.32\textwidth}\centering
\begin{tikzpicture}
  \node[v] (u) at (0,0) {$u$};
  \node[v] (v) at (2.6,0) {$v$};
  \node[v] (d) at (1.3,2.0) {$d$};
  \node[v] (s) at (1.3,0.75) {$\sigma_W$};
  \node[v] (p) at (1.3,-1.3) {$\bar P$};
  \draw[dir] (p) -- (u); \draw[dir] (p) -- (v);
  \draw[dir] (p.east) to[out=0,in=0,looseness=1.7] (d.east);
  \draw[dir] (u) -- (v);
  \draw[lat] (s) -- (u); \draw[lat] (s) -- (v);
  \draw[dir] (u) -- (d); \draw[dir] (v) -- (d);
\end{tikzpicture}
\panel{(a) $\mathcal{G}=\mathcal{D}+\sigma_W$}
\end{minipage}\hfill
\begin{minipage}[b]{0.32\textwidth}\centering
\begin{tikzpicture}
  \node[v] (u) at (0,0) {$u$};
  \node[v] (v) at (2.6,0) {$v$};
  \node[v] (d) at (1.3,2.0) {$d$};
  \node[v] (s) at (1.3,0.75) {$\sigma_W$};
  \node[v] (p) at (1.3,-1.3) {$\bar P$};
  \draw[dir] (p) -- (u); \draw[dir] (p) -- (v);
  \draw[dir] (p.east) to[out=0,in=0,looseness=1.7] (d.east);
  \draw[dir] (u) -- (v);
  \draw[lat] (s) -- (u); \draw[lat] (s) -- (v);
  \draw[dir,red] (d) -- (u); \draw[dir,red] (d) -- (v);
\end{tikzpicture}
\panel{(b) $\mathcal{G}'=\mathcal{D}'+\sigma_W$}
\end{minipage}\hfill
\begin{minipage}[b]{0.32\textwidth}\centering
\begin{tikzpicture}
  \node[v] (u) at (0,0) {$u$};
  \node[v] (v) at (2.6,0) {$v$};
  \node[v] (d) at (1.3,2.0) {$d$};
  \node[v] (s) at (1.3,0.75) {$\sigma_W$};
  \node[v] (p) at (1.3,-1.3) {$\bar P$};
  \draw[dir] (p) -- (u); \draw[dir] (p) -- (v);
  \draw[dir] (p.east) to[out=0,in=0,looseness=1.7] (d.east);
  \draw[dir] (u) -- (v);
  \draw[lat] (s) -- (u); \draw[lat] (s) -- (v);
  \draw[dir] (u) -- (d); \draw[dir] (v) -- (d);
  \draw[lat,red] (s) -- (d);
\end{tikzpicture}
\panel{(c) auxiliary $\hat {\mathcal{G}}=\mathcal{G}+(\sigma_W\to d)$}
\end{minipage}
\caption{Adding one node $d$ to $S_i$ as in \cref{lem:access}, and the graphs
in the proof of \cref{lem:onenode}, for $F=\{u,v\}$ and $X=\emptyset$, so $\bar P=P$. Only
edges at $u$, $v$ and $d$ are shown. (a)~$\mathcal{D}\in[\mathcal{H}\langle W,S_i\rangle]$ for $W=\{u,v\}$,
with $u\to v$ covered and shared parents $P=\pa(W)\cup S_i$, and $d$ has
parents $P\cup\{u,v\}$. (b)~Reversing $v\to d$ and then $u\to d$ (red) gives
$\mathcal{D}'\in[\mathcal{H}\langle W,S_{i+1}\rangle]$, where $S_{i+1}=S_i\cup\{d\}$. (c)~The edge $\sigma_W\to d$ (red)
is added only in the proof, to make the reversals covered: it gives $d$ the parents
$\bar P\cup\{\sigma_W,u,v\}$, so $v\to d$ and then $u\to d$ are covered, and
$\hat {\mathcal{G}}$ is Markov equivalent to $\hat {\mathcal{G}}'=\mathcal{G}'+(\sigma_W\to d)$.}
\label{fig:step}
\end{figure}

\begin{proof}
We write the proof for $W=\{u,v\}$; for $W=\{k\}$ drop $v$. We first pick
the node $d$ to add and build $\mathcal{D}$. The directed part of $\mathcal{H}$ is acyclic, so $S'\setminus S$ has a node $d$ with no directed
edge into it from the rest of that set. The local tests of \cref{lem:joint}
hold at $u$ and $v$ with targets $P$ and $P\cup\{u\}$ (proof of
\cref{thm:fanghe}(a)); we check them at $d\in\sib(u)\cap\sib(v)$ with target
$P\cup\{u,v\}$, and \cref{lem:joint} with $m=3$ gives $\mathcal{D}$
(\cref{fig:step}(a)). Note that
$u,v\in\sib(d)$.
\begin{itemize}
  \item (L1): a parent $p$ of $d$ lies in $\pa(u)\cup\sib(u)$
    (\cref{lem:local}(a)). If $p\in\sib(u)$, $S'\in\mathscr{P}(W)$ gives
    $p\in S'\cup\pa(W)$, and the choice of $d$ gives $p\in P$.
  \item (L2): $N_3=(P\cup W)\setminus\pa(d)\subseteq\sib(d)$, by
    \cref{lem:local}(a) for the nodes of $\pa(W)$, and because $S\cup\{d\}$
    is a clique and $d\to s$ would contradict $S\in\mathscr{P}(W)$. $N_3$ is a
    clique: $\pa(u)\cap\sib(d)$ and $\pa(v)\cap\sib(d)$ are cliques
    (\cref{lem:local}(b)), $\pa(u)$ is adjacent to all of
    $\sib(u)\supseteq(\pa(v)\setminus\pa(u))\cup S$ and $\pa(v)$ to all of $\sib(v)\supseteq S$
    (\cref{lem:local}(a)), and $u,v$ are adjacent to all of $P$. A violation
    $c\to t$ with $t\in N_3$ and $c\in\adj(d)\setminus(P\cup W)$ is
    impossible: $t\in W$ puts $c$ in $\pa(W)$; $t\in\pa(w)$, $w\in W$,
    contradicts \cref{lem:local}(c) at $w$; and $t\in S$ gives
    $c\in\sib(u)$ by \cref{lem:local}(a), contradicting $S\in\mathscr{P}(W)$.
\end{itemize}
Next, we show that reversing the edges into $d$ gives $\mathcal{D}'$. In $\mathcal{D}$,
$v\to d$ is covered; after reversing it, $u\to d$ is covered
(\cref{fig:step}(b)). Both
edges are undirected in $\mathcal{H}$, so the reversals stay in $[\mathcal{H}]$
\citep{chickering1995}, and in $\mathcal{D}'$ the nodes of $W$ have the parents
$P\cup\{d\}$ outside $W$. So $S_i\cup\{d\}\in\mathscr{P}(W)$ and
$\mathcal{D}'\in[\mathcal{H}\langle W,S_i\cup\{d\}\rangle]$ (\cref{thm:fanghe}(b)); repeat with
$S_i\cup\{d\}$.
\end{proof}

Next, we show how enlargement by one node affects $\phi_W$.

\begin{lemma}[Monotonicity for one added node]
\label[lemma]{lem:onenode}
Let $\mathcal{D},\mathcal{D}'$ be a step of \cref{lem:access}, and let $\mathcal{G}=(\mathcal{D}+\sigma_W)-X$ and
$\mathcal{G}'=(\mathcal{D}'+\sigma_W)-X$.
\begin{enumerate}[(a)]
  \item If $F\cap Z=\emptyset$, then $\sigma_W\nci Y\mid Z$ in $\mathcal{G}'$
    implies $\sigma_W\nci Y\mid Z$ in $\mathcal{G}$.
  \item If $F\cap Z\neq\emptyset$, then $\sigma_W\nci Y\mid Z$ in $\mathcal{G}$
    implies $\sigma_W\nci Y\mid Z$ in $\mathcal{G}'$.
\end{enumerate}
\end{lemma}

\begin{proof}
We first relate $\mathcal{G}$ and $\mathcal{G}'$ by two Markov equivalent
auxiliary graphs. Let $P=\pa(W)\cup S_i$. If $d\in X$, then $\mathcal{G}=\mathcal{G}'$; otherwise let $\bar P=P\setminus X$, so
that $\pa_{\mathcal{G}}(d)=\bar P\cup F$, $\pa_{\mathcal{G}'}(d)=\bar P$ and
$\pa_{\mathcal{G}'}(w)\supseteq\bar P\cup\{\sigma_W,d\}$ for $w\in F$. Let
$\hat {\mathcal{G}}=\mathcal{G}+(\sigma_W\to d)$ and $\hat {\mathcal{G}}'=\mathcal{G}'+(\sigma_W\to d)$
(\cref{fig:step}(c)). Three facts:
\begin{enumerate}
  \item $\hat {\mathcal{G}}$ and $\hat {\mathcal{G}}'$ are Markov equivalent: in $\hat {\mathcal{G}}$ the edges
    $w\to d$, $w\in F$, reversed from the last to the first, are each
    covered, and the result is $\hat {\mathcal{G}}'$ \citep{chickering1995}.
  \item Adding an edge preserves d-connection: the path's edges remain, and
    ancestors of $Z$ remain ancestors.
  \item $\sigma_W$ is a root and lies in $\{\sigma_W,Y\}\cup Z$, so adding $\sigma_W\to d$ does
    not change the ancestral set $A$ of $\{\sigma_W,Y\}\cup Z$ in $\mathcal{G}$, nor $A'$ in
    $\mathcal{G}'$. Let $\mathcal{M},\hat {\mathcal{M}},\mathcal{M}',\hat {\mathcal{M}}'$ be the moral graphs of the four graphs on
    these sets \citep{lauritzen1996}.
\end{enumerate}
\emph{(a)} Let $\sigma_W\nci Y\mid Z$ in $\mathcal{G}'$; by facts 2 and 1 it
holds in $\hat {\mathcal{G}}$. The extra edges of $\hat {\mathcal{M}}$ over $\mathcal{M}$ are $\sigma_W-d$ and the
marriages of $\sigma_W$ with $\bar P\cup F$, present only if $d\in A$. Then any
$w_0\in F$ lies in $A$ and has parents $\supseteq\bar P\cup\{\sigma_W\}$ and child
$d$, so $\mathcal{M}$ contains $\sigma_W-w_0-d$ and these marriages. Replacing $\sigma_W-d$ by
$\sigma_W-w_0-d$, with $w_0\notin Z$, turns a path avoiding $Z$ in $\hat {\mathcal{M}}$ into one
in $\mathcal{M}$, so $\sigma_W\nci Y\mid Z$ in $\mathcal{G}$.

\emph{(b)} Let $\sigma_W\nci Y\mid Z$ in $\mathcal{G}$; by facts 2 and 1
it holds in $\hat {\mathcal{G}}'$. Take $w\in F\cap Z\subseteq A'$. In $\mathcal{G}'$, $\sigma_W$, $d$
and $\bar P=\pa_{\mathcal{G}'}(d)$ are parents of $w$, so $\mathcal{M}'$ already contains $\sigma_W-d$
and the marriages of $\sigma_W$ with $\bar P$. Hence $\hat {\mathcal{M}}'=\mathcal{M}'$, and
$\sigma_W\nci Y\mid Z$ in $\mathcal{G}'$.
\end{proof}

\begin{proof}[Proof of \cref{thm:mono}]
By \cref{lem:mpdagform}(b), $\phi_W(S_i)$ is $\sigma_W\nci Y\mid Z$ in
$(\mathcal{D}+\sigma_W)-X$ for any $\mathcal{D}\in[\mathcal{H}\langle W,S_i\rangle]$.
Chaining the steps of \cref{lem:access} (one is shown in \cref{fig:step}),
\cref{lem:onenode}(a) gives (a) and \cref{lem:onenode}(b) gives (b).
\end{proof}

\subsection{The Test}
\label{app:testproofs}

\begin{proof}[Proof of \cref{lem:unions}]
The condition for deleting $s$ only becomes easier to meet as $S$ shrinks,
because $c$ must lie outside $S$. If some $S'\in\mathscr{P}(W)$ with
$S'\subseteq K$ lies in $S$ before some $s\in S'$ is deleted, the $c$ that
deletes $s$ lies outside $S\supseteq S'$, contradicting
$S'\in\mathscr{P}(W)$ by \cref{thm:fanghe}(a). The result is a clique with no
such $c$, so it lies in $\mathscr{P}(W)$.
\end{proof}

\begin{proof}[Proof of \cref{thm:test}]
If $W\subseteq X$, then $F=\emptyset$ and every switch is blocked at $X$
(\cref{lem:mpdagform}(b)). Otherwise, we first reduce the question to
$\phi_W(S)$ for some $S\in\mathscr{P}(W)$: $k\in R$, or some DAG of $[\mathcal{H}]$ is a
witness at $u-v$, if and only if some $\mathcal{D}\in[\mathcal{H}\langle W,S\rangle]$, for some
$S\in\mathscr{P}(W)$, has a node of $W$ relevant in $\mathcal{D}$; for an edge, (W1)
puts every witness in such a class. By \cref{lem:mpdagform}(b), this holds
if and only if $\phi_W(S)$ for some $S\in\mathscr{P}(W)$. Next, we reduce to a
single $S$. If $F\cap Z=\emptyset$, \cref{thm:mono}(a) with $\emptyset\subseteq S$ reduces
this to $S=\emptyset$ (\cref{fig:mono}(a)). Otherwise $S$ is a clique, so it
lies in a maximal clique $K$ of the skeleton of $\mathcal{H}$ on $\sib(W)$, and
$S\subseteq S^*_K\in\mathscr{P}(W)$ (\cref{lem:unions});
\cref{thm:mono}(b) reduces the check to $S^*_K$ (\cref{fig:mono}(b)).
\end{proof}

\begin{proof}[Proof of \cref{prop:cost}]
\emph{(a)} Each application of a Meek rule orients one of at most $|V|^2$
edges, so a closure is polynomial \citep{meek1995}, and so is an MPDAG
d-separation (\cref{sec:background}).

\emph{(b)} If $F\cap Z=\emptyset$ or $\sib(W)=\emptyset$, there is one test.
Otherwise there is one per maximal clique of the skeleton on $\sib(W)$. The
undirected edges of $\mathcal{H}$ are undirected in the CPDAG of
$[\mathcal{H}]$, so $\sib(W)$ lies in a bucket of that CPDAG, which is
chordal \citep{andersson1997}; so is the skeleton on $\sib(W)$, and a chordal
graph has at most as many maximal cliques as nodes.

\emph{(c)} The maximal cliques of a chordal graph are listed in polynomial
time \citep{tarjan1984}, each $S^*_K$ is found by at most $|K|$ deletions
(\cref{lem:unions}), and there are at most $|V|$ nodes and $|V|^2$ edges to
test.
\end{proof}

\section{Proofs for \texorpdfstring{\cref{sec:ida}}{Section 6}}
\label{app:ida}

\begin{proof}[Proof of \cref{thm:ida}]
\emph{Step 1.} We first show that the true effect lies in $\mathscr{V}$. By assumption, the true
DAG $\mathcal{D}$ lies in $[\mathcal{H}]$. A node $m$ that is not sourceless has, for $i\in\clean(m)$,
the same mechanism in $\pi^0$ and $\pi^i$, which by positivity is
$\pi^i(x_m\mid x_{\pa_{\mathcal{D}}(m)})$, the mechanism of $T_{\mathcal{D}}$. So $\pi^0$ and $T_{\mathcal{D}}$
differ only at sourceless nodes, which are irrelevant by (ii), and Fact A gives
$\pi^0(y\mid\doop(x),z)=e(\mathcal{D},T_{\mathcal{D}})\in\mathscr{V}$.

\emph{Step 2.} Next, we show that each branch splits $[\mathcal{L}]$ into two
non-empty parts. An undirected edge of an MPDAG
occurs in both orientations among the DAGs it represents, by completeness of
Meek's rules for background knowledge \citep{meek1995}. So both $\mathcal{L}+\{u\to v\}$
and $\mathcal{L}+\{v\to u\}$ are consistent, their closures are MPDAGs, and by
soundness of the rules $[\mathcal{L}_1]$ and $[\mathcal{L}_2]$ are the DAGs of $[\mathcal{L}]$ with each
orientation. Hence $[\mathcal{L}]$ is the disjoint union of the non-empty sets $[\mathcal{L}_1]$
and $[\mathcal{L}_2]$.

\emph{Step 3.} We then show that the recursion ends. Each branch directs at least one undirected edge.
A fully directed $\mathcal{L}$ represents a single DAG, in which (i) holds and no
undirected edge can carry a witness.

\emph{Step 4.} We then show that all DAGs of a leaf give the same value. The proof of \cref{prop:sufficiency} goes
through with $\mathcal{L}$ in place of $\mathcal{H}$. Chickering's sequence of covered reversals
between $\mathcal{D}_1,\mathcal{D}_2\in[\mathcal{L}]$ never reverses an edge on which they agree, so it
keeps the directed edges of $\mathcal{L}$ and stays in $[\mathcal{L}]$, and each reversed edge is
undirected in $\mathcal{L}$. Fact B is needed only within $[\mathcal{L}]$, which is (i) in $\mathcal{L}$;
it applies to $T_{\mathcal{D}_1}$, which is Markov to $\mathcal{D}_1$. Sourceless nodes are irrelevant
in every DAG of $[\mathcal{H}]\supseteq[\mathcal{L}]$. At an edge that is undirected in $\mathcal{L}$ and
covered in $\mathcal{D}_1$, the reversed DAG is in $[\mathcal{L}]$, so with no witness in $\mathcal{L}$
the label-crossing case applies; the other two cases carry over. Also, $T_{\mathcal{D}}$ depends only on $\mathcal{D}$ and the
source distributions, not on $\mathcal{L}$.

Finally, by Steps 2 and 3 the leaves partition $[\mathcal{H}]$, and by
Step~4 every $\mathcal{D}$ in a leaf $\mathcal{L}$ has $e(\mathcal{D},T_{\mathcal{D}})$ equal to the value returned
at $\mathcal{L}$. So the leaf values form $\mathscr{V}$, which contains the truth by
Step~1.
\end{proof}

\vskip 0.2in
\bibliography{references}

@article{andersson1997,
  author  = {Andersson, Steen A. and Madigan, David and Perlman, Michael D.},
  title   = {A Characterization of {M}arkov Equivalence Classes for Acyclic Digraphs},
  journal = {Annals of Statistics},
  volume  = {25},
  number  = {2},
  pages   = {505--541},
  year    = {1997}
}

@inproceedings{bareinboim2012,
  author    = {Bareinboim, Elias and Pearl, Judea},
  title     = {Transportability of Causal Effects: Completeness Results},
  booktitle = {Proceedings of the Twenty-Sixth {AAAI} Conference on Artificial Intelligence},
  pages     = {698--704},
  year      = {2012}
}

@inproceedings{chickering1995,
  author    = {Chickering, David Maxwell},
  title     = {A Transformational Characterization of Equivalent {B}ayesian Network Structures},
  booktitle = {Proceedings of the Eleventh Conference on Uncertainty in Artificial Intelligence},
  year      = {1995}
}

@techreport{dor1992,
  author      = {Dor, Dorit and Tarsi, Michael},
  title       = {A Simple Algorithm to Construct a Consistent Extension of a Partially Oriented Graph},
  institution = {Cognitive Systems Laboratory, UCLA},
  number      = {R-185},
  year        = {1992}
}

@inproceedings{fang2020,
  author    = {Fang, Zhuangyan and He, Yangbo},
  title     = {{IDA} with Background Knowledge},
  booktitle = {Proceedings of the 36th Conference on Uncertainty in Artificial Intelligence},
  series    = {Proceedings of Machine Learning Research},
  volume    = {124},
  pages     = {270--279},
  year      = {2020}
}

@article{hauser2012,
  author  = {Hauser, Alain and B{\"u}hlmann, Peter},
  title   = {Characterization and Greedy Learning of Interventional {M}arkov Equivalence Classes of Directed Acyclic Graphs},
  journal = {Journal of Machine Learning Research},
  volume  = {13},
  number  = {79},
  pages   = {2409--2464},
  year    = {2012}
}

@inproceedings{kocaoglu2019,
  author    = {Kocaoglu, Murat and Jaber, Amin and Shanmugam, Karthikeyan and Bareinboim, Elias},
  title     = {Characterization and Learning of Causal Graphs with Latent Variables from Soft Interventions},
  booktitle = {Advances in Neural Information Processing Systems},
  year      = {2019}
}

@misc{laplante2025,
  author       = {LaPlante, Sara and Perkovi{\'c}, Emilija},
  title        = {Identifying Conditional Causal Effects in {MPDAG}s},
  howpublished = {arXiv:2507.15842},
  year         = {2025}
}

@book{lauritzen1996,
  author    = {Lauritzen, Steffen L.},
  title     = {Graphical Models},
  publisher = {Oxford University Press},
  year      = {1996}
}

@inproceedings{lee2020,
  author    = {Lee, Sanghack and Correa, Juan and Bareinboim, Elias},
  title     = {General Transportability -- Synthesizing Observations and Experiments from Heterogeneous Domains},
  booktitle = {Proceedings of the {AAAI} Conference on Artificial Intelligence},
  volume    = {34},
  pages     = {10210--10217},
  year      = {2020}
}

@article{maathuis2009,
  author  = {Maathuis, Marloes H. and Kalisch, Markus and B{\"u}hlmann, Peter},
  title   = {Estimating High-Dimensional Intervention Effects from Observational Data},
  journal = {Annals of Statistics},
  volume  = {37},
  number  = {6A},
  pages   = {3133--3164},
  year    = {2009}
}

@inproceedings{meek1995,
  author    = {Meek, Christopher},
  title     = {Causal Inference and Causal Explanation with Background Knowledge},
  booktitle = {Proceedings of the Eleventh Conference on Uncertainty in Artificial Intelligence},
  pages     = {403--410},
  year      = {1995}
}

@inproceedings{meek1995strong,
  author    = {Meek, Christopher},
  title     = {Strong Completeness and Faithfulness in {B}ayesian Networks},
  booktitle = {Proceedings of the Eleventh Conference on Uncertainty in Artificial Intelligence},
  year      = {1995}
}

@article{mooij2020,
  author  = {Mooij, Joris M. and Magliacane, Sara and Claassen, Tom},
  title   = {Joint Causal Inference from Multiple Contexts},
  journal = {Journal of Machine Learning Research},
  volume  = {21},
  number  = {99},
  pages   = {1--108},
  year    = {2020}
}

@inproceedings{perkovic2017,
  author    = {Perkovi{\'c}, Emilija and Kalisch, Markus and Maathuis, Marloes H.},
  title     = {Interpreting and Using {CPDAG}s with Background Knowledge},
  booktitle = {Proceedings of the 33rd Conference on Uncertainty in Artificial Intelligence},
  year      = {2017}
}

@inproceedings{perkovic2020,
  author    = {Perkovi{\'c}, Emilija},
  title     = {Identifying Causal Effects in Maximally Oriented Partially Directed Acyclic Graphs},
  booktitle = {Proceedings of the 36th Conference on Uncertainty in Artificial Intelligence},
  series    = {Proceedings of Machine Learning Research},
  volume    = {124},
  pages     = {530--539},
  year      = {2020}
}

@article{tarjan1984,
  author  = {Tarjan, Robert E. and Yannakakis, Mihalis},
  title   = {Simple Linear-Time Algorithms to Test Chordality of Graphs, Test Acyclicity of Hypergraphs, and Selectively Reduce Acyclic Hypergraphs},
  journal = {SIAM Journal on Computing},
  volume  = {13},
  number  = {3},
  pages   = {566--579},
  year    = {1984}
}

@inproceedings{verma1990,
  author    = {Verma, Thomas and Pearl, Judea},
  title     = {Equivalence and Synthesis of Causal Models},
  booktitle = {Proceedings of the Sixth Conference on Uncertainty in Artificial Intelligence},
  year      = {1990}
}

@inproceedings{wienobst2021,
  author    = {Wien{\"o}bst, Marcel and Bannach, Max and Li{\'s}kiewicz, Maciej},
  title     = {Extendability of Causal Graphical Models: Algorithms and Computational Complexity},
  booktitle = {Proceedings of the 37th Conference on Uncertainty in Artificial Intelligence},
  series    = {Proceedings of Machine Learning Research},
  volume    = {161},
  pages     = {1248--1257},
  year      = {2021}
}

@inproceedings{yang2018,
  author    = {Yang, Karren D. and Katcoff, Abigail and Uhler, Caroline},
  title     = {Characterizing and Learning Equivalence Classes of Causal {DAG}s under Interventions},
  booktitle = {Proceedings of the 35th International Conference on Machine Learning},
  series    = {Proceedings of Machine Learning Research},
  volume    = {80},
  pages     = {5541--5550},
  year      = {2018}
}

@article{maathuis2010,
  author  = {Maathuis, Marloes H. and Colombo, Diego and Kalisch, Markus and B{\"u}hlmann, Peter},
  title   = {Predicting Causal Effects in Large-Scale Systems from Observational Data},
  journal = {Nature Methods},
  volume  = {7},
  number  = {4},
  pages   = {247--248},
  year    = {2010}
}

@article{sachs2005,
  author  = {Sachs, Karen and Perez, Omar and Pe'er, Dana and Lauffenburger, Douglas A. and Nolan, Garry P.},
  title   = {Causal Protein-Signaling Networks Derived from Multiparameter Single-Cell Data},
  journal = {Science},
  volume  = {308},
  number  = {5721},
  pages   = {523--529},
  year    = {2005}
}

@article{huang2020,
  author  = {Huang, Biwei and Zhang, Kun and Zhang, Jiji and Ramsey, Joseph and
             Sanchez-Romero, Ruben and Glymour, Clark and Sch{\"o}lkopf, Bernhard},
  title   = {Causal Discovery from Heterogeneous/Nonstationary Data},
  journal = {Journal of Machine Learning Research},
  volume  = {21},
  number  = {89},
  pages   = {1--53},
  year    = {2020}
}

@inproceedings{li2023,
  author    = {Li, Adam and Jaber, Amin and Bareinboim, Elias},
  title     = {Causal Discovery from Observational and Interventional Data across Multiple Environments},
  booktitle = {Advances in Neural Information Processing Systems 36},
  year      = {2023}
}

@article{henckel2022,
  author  = {Henckel, Leonard and Perkovi{\'c}, Emilija and Maathuis, Marloes H.},
  title   = {Graphical Criteria for Efficient Total Effect Estimation via
             Adjustment in Causal Linear Models},
  journal = {Journal of the Royal Statistical Society Series B: Statistical Methodology},
  volume  = {84},
  number  = {2},
  pages   = {579--599},
  year    = {2022}
}

@inproceedings{pearl2011,
  author    = {Pearl, Judea and Bareinboim, Elias},
  title     = {Transportability of Causal and Statistical Relations: A Formal Approach},
  booktitle = {Proceedings of the Twenty-Fifth {AAAI} Conference on Artificial Intelligence},
  pages     = {247--254},
  year      = {2011}
}

@inproceedings{bareinboim2013meta,
  author    = {Bareinboim, Elias and Pearl, Judea},
  title     = {Meta-Transportability of Causal Effects: A Formal Approach},
  booktitle = {Proceedings of the Sixteenth International Conference on Artificial Intelligence and Statistics},
  series    = {Proceedings of Machine Learning Research},
  volume    = {31},
  pages     = {135--143},
  year      = {2013}
}

@inproceedings{bareinboim2013mz,
  author    = {Bareinboim, Elias and Lee, Sanghack and Honavar, Vasant and Pearl, Judea},
  title     = {Transportability from Multiple Environments with Limited Experiments},
  booktitle = {Advances in Neural Information Processing Systems 26},
  year      = {2013}
}

@inproceedings{jalaldoust2024,
  author    = {Jalaldoust, Kasra and Bellot, Alexis and Bareinboim, Elias},
  title     = {Partial Transportability for Domain Generalization},
  booktitle = {Advances in Neural Information Processing Systems 37},
  year      = {2024}
}

@inproceedings{jaber2018,
  author    = {Jaber, Amin and Zhang, Jiji and Bareinboim, Elias},
  title     = {Causal Identification under {M}arkov Equivalence},
  booktitle = {Proceedings of the Thirty-Fourth Conference on Uncertainty in Artificial Intelligence},
  year      = {2018}
}

@inproceedings{hyttinen2015,
  author    = {Hyttinen, Antti and Eberhardt, Frederick and J{\"a}rvisalo, Matti},
  title     = {Do-calculus When the True Graph Is Unknown},
  booktitle = {Proceedings of the Thirty-First Conference on Uncertainty in Artificial Intelligence},
  pages     = {395--404},
  year      = {2015}
}

@inproceedings{teh2025,
  author    = {Teh, Kai Z. and Sadeghi, Kayvan and Soo, Terry},
  title     = {Towards Robust Causal Effect Identification Beyond {M}arkov Equivalence},
  booktitle = {Proceedings of the 42nd International Conference on Machine Learning},
  series    = {Proceedings of Machine Learning Research},
  volume    = {267},
  year      = {2025}
}

@inproceedings{bellot2024,
  author    = {Bellot, Alexis},
  title     = {Towards Bounding Causal Effects under {M}arkov Equivalence},
  booktitle = {Proceedings of the Fortieth Conference on Uncertainty in Artificial Intelligence},
  series    = {Proceedings of Machine Learning Research},
  volume    = {244},
  pages     = {308--332},
  year      = {2024}
}

@inproceedings{magliacane2018,
  author    = {Magliacane, Sara and van Ommen, Thijs and Claassen, Tom and Bongers, Stephan and Versteeg, Philip and Mooij, Joris M.},
  title     = {Domain Adaptation by Using Causal Inference to Predict Invariant Conditional Distributions},
  booktitle = {Advances in Neural Information Processing Systems 31},
  year      = {2018}
}

@misc{subbaswamy2020,
  author       = {Subbaswamy, Adarsh and Saria, Suchi},
  title        = {{I-SPEC}: An End-to-End Framework for Learning Transportable, Shift-Stable Models},
  howpublished = {arXiv:2002.08948},
  year         = {2020}
}

@inproceedings{lelova2026,
  author    = {Lelova, Konstantina and Cooper, Gregory F. and Triantafillou, Sofia},
  title     = {Transportability without Graphs: A {B}ayesian Approach to Identifying s-Admissible Backdoor Sets},
  booktitle = {Proceedings of the 29th International Conference on Artificial Intelligence and Statistics},
  series    = {Proceedings of Machine Learning Research},
  volume    = {300},
  year      = {2026}
}

@techreport{li2024,
  author      = {Li, Adam and Jaber, Amin and Bareinboim, Elias},
  title       = {Characterizing and Learning Multi-Domain Causal Structures from Observational and Experimental Data},
  institution = {Causal Artificial Intelligence Lab, Columbia University},
  number      = {R-114},
  year        = {2024}
}

@misc{park2026,
  author       = {Park, Min Woo and Lee, Sanghack},
  title        = {Generalizing Causal Decision-Making: {M}arkov Equivalence, Transportability and Counterfactuals},
  howpublished = {arXiv:2611.14066},
  year         = {2026}
}

\end{document}